\documentclass[10pt,journal,compsoc]{IEEEtran}
\IEEEoverridecommandlockouts
\usepackage{amsmath,amssymb,amsthm}

\DeclareMathAlphabet{\pazocal}{OMS}{zplm}{m}{n}
\usepackage{textcomp}

\usepackage{cite}
\usepackage{graphicx}
\usepackage{xcolor}
\usepackage{float}
\usepackage{placeins}
\usepackage{multirow}
\usepackage{booktabs}
\usepackage{subcaption}
\usepackage{xspace}
\usepackage{soul}
\usepackage{cuted}
\usepackage{balance}
\usepackage{enumitem}
\setlist[itemize]{leftmargin=*}
\usepackage{psfrag}
\usepackage{tikz}
\usepackage[ruled,vlined,linesnumbered]{algorithm2e}

\usepackage{pgfplots}
\pgfplotsset{compat=1.18}
\definecolor{gurobicolor}{HTML}{e74c3c}
\definecolor{hybridcolor}{HTML}{27ae60}
\newlength\fheight
\newlength\fwidth

\usepackage{listings}
\usepackage[acronyms,nonumberlist,nopostdot,nomain,nogroupskip,%
            acronymlists={hidden}]{glossaries}
\newglossary[algh]{hidden}{acrh}{acnh}{Hidden Acronyms}

\usepackage{todonotes}

\usepackage{xurl}
\usepackage[hidelinks]{hyperref}
\usepackage[capitalise]{cleveref}
\crefname{section}{Sect.}{Sects.}
\crefname{figure}{Fig.}{Figs.}
\crefname{table}{Tab.}{Tabs.}
\crefname{equation}{Eq.}{Eqs.}

\usetikzlibrary{external}
\makeatletter
\renewcommand{\todo}[2][]{\tikzexternaldisable\@todo[#1]{#2}\tikzexternalenable}
\makeatother

\newcommand{\name}{ARISE\xspace}

\newcommand{\ai}{\gls{ai}\xspace}
\newcommand{\ran}{\gls{ran}\xspace}
\newcommand{\mig}{\gls{mig}\xspace}
\newcommand{\ts}{\gls{ts}\xspace}
\newcommand{\mps}{\gls{mps}\xspace}
\newcommand{\gpu}{\gls{gpu}\xspace}
\newcommand{\gpus}{\glspl{gpu}\xspace}
\newtheorem{proposition}{Proposition}

\theoremstyle{remark}
\newtheorem{remark}{Remark}
\newacronym{3gpp}{3GPP}{3rd Generation Partnership Project}
\newacronym{4g}{4G}{4th generation}
\newacronym{5g}{5G}{5th generation}
\newacronym{6g}{6G}{6th generation}
\newacronym{5gc}{5GC}{5G Core}
\newacronym{adc}{ADC}{Analog to Digital Converter}
\newacronym{aerpaw}{AERPAW}{Aerial Experimentation and Research Platform for Advanced Wireless}
\newacronym{ai}{AI}{Artificial Intelligence}
\newacronym{aimd}{AIMD}{Additive Increase Multiplicative Decrease}
\newacronym{am}{AM}{Acknowledged Mode}
\newacronym{cuda}{CUDA}{Compute Unified Device Architecture}
\newacronym{amc}{AMC}{Adaptive Modulation and Coding}
\newacronym{amf}{AMF}{Access and Mobility Management Function}
\newacronym{aops}{AOPS}{Adaptive Order Prediction Scheduling}
\newacronym{api}{API}{Application Programming Interface}
\newacronym{apn}{APN}{Access Point Name}
\newacronym{ap}{AP}{Application Protocol}
\newacronym{aqm}{AQM}{Active Queue Management}
\newacronym{ausf}{AUSF}{Authentication Server Function}
\newacronym{avc}{AVC}{Advanced Video Coding}
\newacronym{awgn}{AGWN}{Additive White Gaussian Noise}
\newacronym{balia}{BALIA}{Balanced Link Adaptation Algorithm}
\newacronym{bbu}{BBU}{Base Band Unit}
\newacronym{bdp}{BDP}{Bandwidth-Delay Product}
\newacronym{ber}{BER}{Bit Error Rate}
\newacronym{bf}{BF}{Beamforming}
\newacronym{bler}{BLER}{Block Error Rate}
\newacronym{brr}{BRR}{Bayesian Ridge Regressor}
\newacronym{bs}{BS}{Base Station}
\newacronym{bsr}{BSR}{Buffer Status Report}
\newacronym{bss}{BSS}{Business Support System}
\newacronym{ca}{CA}{Carrier Aggregation}
\newacronym{caas}{CaaS}{Connectivity-as-a-Service}
\newacronym{cb}{CB}{Code Block}
\newacronym{cc}{CC}{Congestion Control}
\newacronym{ccid}{CCID}{Congestion Control ID}
\newacronym{cco}{CC}{Carrier Component}
\newacronym{cd}{CD}{Continuous Delivery}
\newacronym{cdd}{CDD}{Cyclic Delay Diversity}
\newacronym{cdf}{CDF}{Cumulative Distribution Function}
\newacronym{cdn}{CDN}{Content Distribution Network}
\newacronym{cli}{CLI}{Command-line Interface}
\newacronym{cn}{CN}{Core Network}
\newacronym{codel}{CoDel}{Controlled Delay Management}
\newacronym{comac}{COMAC}{Converged Multi-Access and Core}
\newacronym{cord}{CORD}{Central Office Re-architected as a Datacenter}
\newacronym{cornet}{CORNET}{COgnitive Radio NETwork}
\newacronym{cosmos}{COSMOS}{Cloud Enhanced Open Software Defined Mobile Wireless Testbed for City-Scale Deployment}
\newacronym{cots}{COTS}{Commercial Off-the-Shelf}
\newacronym{cp}{CP}{Control Plane}
\newacronym{cyp}{CP}{Cyclic Prefix}
\newacronym{up}{UP}{User Plane}
\newacronym{cpu}{CPU}{Central Processing Unit}
\newacronym{cqi}{CQI}{Channel Quality Information}
\newacronym{cr}{CR}{Cognitive Radio}
\newacronym{cran}{CRAN}{Cloud \gls{ran}}
\newacronym{crs}{CRS}{Cell Reference Signal}
\newacronym{csi}{CSI}{Channel State Information}
\newacronym{csirs}{CSI-RS}{Channel State Information - Reference Signal}
\newacronym{cu}{CU}{Central Unit}
\newacronym{d2tcp}{D$^2$TCP}{Deadline-aware Data center TCP}
\newacronym{d3}{D$^3$}{Deadline-Driven Delivery}
\newacronym{dac}{DAC}{Digital to Analog Converter}
\newacronym{dag}{DAG}{Directed Acyclic Graph}
\newacronym{das}{DAS}{Distributed Antenna System}
\newacronym{dash}{DASH}{Dynamic Adaptive Streaming over HTTP}
\newacronym{dc}{DC}{Dual Connectivity}
\newacronym{dccp}{DCCP}{Datagram Congestion Control Protocol}
\newacronym{dce}{DCE}{Direct Code Execution}
\newacronym{dci}{DCI}{Downlink Control Information}
\newacronym{dctcp}{DCTCP}{Data Center TCP}
\newacronym{dl}{DL}{Downlink}
\newacronym{dma}{DMA}{Direct Memory Access}
\newacronym{dmr}{DMR}{Deadline Miss Ratio}
\newacronym{dmrs}{DMRS}{DeModulation Reference Signal}
\newacronym{drlcc}{DRL-CC}{Deep Reinforcement Learning Congestion Control}
\newacronym{dnn}{DNN}{Deep Neural Network}
\newacronym{drs}{DRS}{Discovery Reference Signal}
\newacronym{du}{DU}{Distributed Unit}
\newacronym{e2e}{E2E}{end-to-end}
\newacronym{earfcn}{EARFCN}{E-UTRA Absolute Radio Frequency Channel Number}
\newacronym{ecaas}{ECaaS}{Edge-Cloud-as-a-Service}
\newacronym{ecn}{ECN}{Explicit Congestion Notification}
\newacronym{edf}{EDF}{Earliest Deadline First}
\newacronym{embb}{eMBB}{Enhanced Mobile Broadband}
\newacronym{empower}{EMPOWER}{EMpowering transatlantic PlatfOrms for advanced WirEless Research}
\newacronym{enb}{eNB}{evolved Node Base}
\newacronym{endc}{EN-DC}{E-UTRAN-\gls{nr} \gls{dc}}
\newacronym{epc}{EPC}{Evolved Packet Core}
\newacronym{eps}{EPS}{Evolved Packet System}
\newacronym{es}{ES}{Edge Server}
\newacronym{etsi}{ETSI}{European Telecommunications Standards Institute}
\newacronym[firstplural=Estimated Times of Arrival (ETAs)]{eta}{ETA}{Estimated Time of Arrival}
\newacronym{eutran}{E-UTRAN}{Evolved Universal Terrestrial Access Network}
\newacronym{faas}{FaaS}{Function-as-a-Service}
\newacronym{fapi}{FAPI}{Functional Application Platform Interface}
\newacronym{fdd}{FDD}{Frequency Division Duplexing}
\newacronym{fdm}{FDM}{Frequency Division Multiplexing}
\newacronym{fdma}{FDMA}{Frequency Division Multiple Access}
\newacronym{fed4fire}{FED4FIRE+}{Federation 4 Future Internet Research and Experimentation Plus}
\newacronym{fir}{FIR}{Finite Impulse Response}
\newacronym{fit}{FIT}{Future \acrlong{iot}}
\newacronym{fpga}{FPGA}{Field Programmable Gate Array}
\newacronym{fr2}{FR2}{Frequency Range 2}
\newacronym{fs}{FS}{Fast Switching}
\newacronym{fscc}{FSCC}{Flow Sharing Congestion Control}
\newacronym{ftp}{FTP}{File Transfer Protocol}
\newacronym{fw}{FW}{Flow Window}
\newacronym{ge}{GE}{Gaussian Elimination}
\newacronym{gnb}{gNB}{Next Generation Node Base}
\newacronym{gop}{GOP}{Group of Pictures}
\newacronym{gpr}{GPR}{Gaussian Process Regressor}
\newacronym{gpu}{GPU}{Graphics Processing Unit}
\newacronym{mig}{MIG}{ Multi-Instance Graphics Processing Unit}
\newacronym{gtp}{GTP}{GPRS Tunneling Protocol}
\newacronym{gtpc}{GTP-C}{GPRS Tunnelling Protocol Control Plane}
\newacronym{gtpu}{GTP-U}{GPRS Tunnelling Protocol User Plane}
\newacronym{gtpv2c}{GTPv2-C}{\gls{gtp} v2 - Control}
\newacronym{gw}{GW}{Gateway}
\newacronym{harq}{HARQ}{Hybrid Automatic Repeat reQuest}
\newacronym{hetnet}{HetNet}{Heterogeneous Network}
\newacronym{hh}{HH}{Hard Handover}
\newacronym{hol}{HOL}{Head-of-Line}
\newacronym{hqf}{HQF}{Highest-quality-first}
\newacronym{hss}{HSS}{Home Subscription Server}
\newacronym{http}{HTTP}{HyperText Transfer Protocol}
\newacronym{ia}{IA}{Initial Access}
\newacronym{iab}{IAB}{Integrated Access and Backhaul}
\newacronym{ic}{IC}{Incident Command}
\newacronym{ietf}{IETF}{Internet Engineering Task Force}
\newacronym{imsi}{IMSI}{International Mobile Subscriber Identity}
\newacronym{imt}{IMT}{International Mobile Telecommunication}
\newacronym{iot}{IoT}{Internet of Things}
\newacronym{ip}{IP}{Internet Protocol}
\newacronym{itu}{ITU}{International Telecommunication Union}
\newacronym{kpi}{KPI}{Key Performance Indicator}
\newacronym{kpm}{KPM}{Key Performance Measurement}
\newacronym{kvm}{KVM}{Kernel-based Virtual Machine}
\newacronym{los}{LoS}{Line of Sight}
\newacronym{lsm}{LSM}{Link-to-System Mapping}
\newacronym{lstm}{LSTM}{Long Short Term Memory}
\newacronym{lte}{LTE}{Long Term Evolution}
\newacronym{lxc}{LXC}{Linux Container}
\newacronym{m2m}{M2M}{Machine to Machine}
\newacronym{mac}{MAC}{Medium Access Control}
\newacronym{manet}{MANET}{Mobile Ad Hoc Network}
\newacronym{mano}{MANO}{Management and Orchestration}
\newacronym{mc}{MC}{Multi-Connectivity}
\newacronym{mcc}{MCC}{Mobile Cloud Computing}
\newacronym{mchem}{MCHEM}{Massive Channel Emulator}
\newacronym{mcs}{MCS}{Modulation and Coding Scheme}
\newacronym{mec2}{MEC}{Multi-access Edge Computing}
\newacronym{mec}{MEC}{Mobile Edge Computing}
\newacronym{mfc}{MFC}{Mobile Fog Computing}
\newacronym{mgen}{MGEN}{Multi-Generator}
\newacronym{mi}{MI}{Mutual Information}
\newacronym{mib}{MIB}{Master Information Block}
\newacronym{miesm}{MIESM}{Mutual Information Based Effective SINR}
\newacronym{mimo}{MIMO}{Multiple Input, Multiple Output}
\newacronym{ml}{ML}{Machine Learning}
\newacronym{mlr}{MLR}{Maximum-local-rate}
\newacronym[plural=\gls{mme}s,firstplural=Mobility Management Entities (MMEs)]{mme}{MME}{Mobility Management Entity}
\newacronym{mmtc}{mMTC}{Massive Machine-Type Communications}
\newacronym{mmwave}{mmWave}{millimeter wave}
\newacronym{mpdccp}{MP-DCCP}{Multipath Datagram Congestion Control Protocol}
\newacronym{mptcp}{MPTCP}{Multipath TCP}
\newacronym{mr}{MR}{Maximum Rate}
\newacronym{mrdc}{MR-DC}{Multi \gls{rat} \gls{dc}}
\newacronym{mse}{MSE}{Mean Square Error}
\newacronym{mss}{MSS}{Maximum Segment Size}
\newacronym{mt}{MT}{Mobile Termination}
\newacronym{mtd}{MTD}{Machine-Type Device}
\newacronym{mtu}{MTU}{Maximum Transmission Unit}
\newacronym{mumimo}{MU-MIMO}{Multi-user \gls{mimo}}
\newacronym{mvno}{MVNO}{Mobile Virtual Network Operator}
\newacronym{nalu}{NALU}{Network Abstraction Layer Unit}
\newacronym{nas}{NAS}{Network Attached Storage}
\newacronym{nat}{NAT}{Network Address Translation}
\newacronym{nbiot}{NB-IoT}{Narrow Band IoT}
\newacronym{nfv}{NFV}{Network Function Virtualization}
\newacronym{nfvi}{NFVI}{Network Function Virtualization Infrastructure}
\newacronym{ni}{NI}{Network Interfaces}
\newacronym{nic}{NIC}{Network Interface Card}
\newacronym{now}{NOW}{Non Overlapping Window}
\newacronym{nsm}{NSM}{Network Service Mesh}
\newacronym{nr}{NR}{New Radio}
\newacronym{nrf}{NRF}{Network Repository Function}
\newacronym{nsa}{NSA}{Non Stand Alone}
\newacronym{nse}{NSE}{Network Slicing Engine}
\newacronym{nssf}{NSSF}{Network Slice Selection Function}
\newacronym{o2i}{O2I}{Outdoor to Indoor}
\newacronym{oai}{OAI}{OpenAirInterface}
\newacronym{oaicn}{OAI-CN}{\gls{oai} \acrlong{cn}}
\newacronym{oairan}{OAI-RAN}{\acrlong{oai} \acrlong{ran}}
\newacronym{oam}{OAM}{Operations, Administration and Maintenance}
\newacronym{ofdm}{OFDM}{Orthogonal Frequency Division Multiplexing}
\newacronym{olia}{OLIA}{Opportunistic Linked Increase Algorithm}
\newacronym{omec}{OMEC}{Open Mobile Evolved Core}
\newacronym{onap}{ONAP}{Open Network Automation Platform}
\newacronym{onf}{ONF}{Open Networking Foundation}
\newacronym{onos}{ONOS}{Open Networking Operating System}
\newacronym{oom}{OOM}{\gls{onap} Operations Manager}
\newacronym{opnfv}{OPNFV}{Open Platform for \gls{nfv}}
\newacronym{oran}{O-RAN}{Open Radio Access Network}
\newacronym{orbit}{ORBIT}{Open-Access Research Testbed for Next-Generation Wireless Networks}
\newacronym{os}{OS}{Operating System}
\newacronym{oss}{OSS}{Operations Support System}
\newacronym{pa}{PA}{Position-aware}
\newacronym{pase}{PASE}{Prioritization, Arbitration, and Self-adjusting Endpoints}
\newacronym{pawr}{PAWR}{Platforms for Advanced Wireless Research}
\newacronym{pbch}{PBCH}{Physical Broadcast Channel}
\newacronym{pcef}{PCEF}{Policy and Charging Enforcement Function}
\newacronym{pcfich}{PCFICH}{Physical Control Format Indicator Channel}
\newacronym{pcrf}{PCRF}{Policy and Charging Rules Function}
\newacronym{pdcch}{PDCCH}{Physical Downlink Control Channel}
\newacronym{pdcp}{PDCP}{Packet Data Convergence Protocol}
\newacronym{pdsch}{PDSCH}{Physical Downlink Shared Channel}
\newacronym{pdu}{PDU}{Packet Data Unit}
\newacronym{pf}{PF}{Proportional Fair}
\newacronym{pgw}{PGW}{Packet Gateway}
\newacronym{phich}{PHICH}{Physical Hybrid ARQ Indicator Channel}
\newacronym{phy}{PHY}{Physical}
\newacronym{pmch}{PMCH}{Physical Multicast Channel}
\newacronym{pmi}{PMI}{Precoding Matrix Indicators}
\newacronym{powder}{POWDER}{Platform for Open Wireless Data-driven Experimental Research}
\newacronym{ppo}{PPO}{Proximal Policy Optimization}
\newacronym{ppp}{PPP}{Poisson Point Process}
\newacronym{prach}{PRACH}{Physical Random Access Channel}
\newacronym{prb}{PRB}{Physical Resource Block}
\newacronym{psnr}{PSNR}{Peak Signal to Noise Ratio}
\newacronym{pss}{PSS}{Primary Synchronization Signal}
\newacronym{pucch}{PUCCH}{Physical Uplink Control Channel}
\newacronym{pusch}{PUSCH}{Physical Uplink Shared Channel}
\newacronym{qam}{QAM}{Quadrature Amplitude Modulation}
\newacronym{qci}{QCI}{\gls{qos} Class Identifier}
\newacronym{qoe}{QoE}{Quality of Experience}
\newacronym{qos}{QoS}{Quality of Service}
\newacronym{quic}{QUIC}{Quick UDP Internet Connections}
\newacronym{rach}{RACH}{Random Access Channel}
\newacronym{ran}{RAN}{Radio Access Network}
\newacronym[firstplural=Radio Access Technologies (RATs)]{rat}{RAT}{Radio Access Technology}
\newacronym{rbg}{RBG}{Resource Block Group}
\newacronym{rcn}{RCN}{Research Coordination Network}
\newacronym{rc}{RC}{RAN Control}
\newacronym{rec}{REC}{Radio Edge Cloud}
\newacronym{red}{RED}{Random Early Detection}
\newacronym{renew}{RENEW}{Reconfigurable Eco-system for Next-generation End-to-end Wireless}
\newacronym{rf}{RF}{Radio Frequency}
\newacronym{rfc}{RFC}{Request for Comments}
\newacronym{rfr}{RFR}{Random Forest Regressor}
\newacronym{ric}{RIC}{RAN Intelligent Controller}
\newacronym{rlc}{RLC}{Radio Link Control}
\newacronym{rlf}{RLF}{Radio Link Failure}
\newacronym{rlnc}{RLNC}{Random Linear Network Coding}
\newacronym{rmr}{RMR}{RIC Message Router}
\newacronym{rmse}{RMSE}{Root Mean Squared Error}
\newacronym{rnis}{RNIS}{Radio Network Information Service}
\newacronym{rr}{RR}{Round Robin}
\newacronym{rrc}{RRC}{Radio Resource Control}
\newacronym{rrm}{RRM}{Radio Resource Management}
\newacronym{rru}{RRU}{Remote Radio Unit}
\newacronym{rs}{RS}{Remote Server}
\newacronym{rsrp}{RSRP}{Reference Signal Received Power}
\newacronym{rsrq}{RSRQ}{Reference Signal Received Quality}
\newacronym{rss}{RSS}{Received Signal Strength}
\newacronym{rssi}{RSSI}{Received Signal Strength Indicator}
\newacronym{rtt}{RTT}{Round Trip Time}
\newacronym{ru}{RU}{Radio Unit}
\newacronym{rw}{RW}{Receive Window}
\newacronym{rx}{RX}{Receiver}
\newacronym{s1ap}{S1AP}{S1 Application Protocol}
\newacronym{sa}{SA}{standalone}
\newacronym{sack}{SACK}{Selective Acknowledgment}
\newacronym{sap}{SAP}{Service Access Point}
\newacronym{sc2}{SC2}{Spectrum Collaboration Challenge}
\newacronym{scef}{SCEF}{Service Capability Exposure Function}
\newacronym{sch}{SCH}{Secondary Cell Handover}
\newacronym{scoot}{SCOOT}{Split Cycle Offset Optimization Technique}
\newacronym{sctp}{SCTP}{Stream Control Transmission Protocol}
\newacronym{sdap}{SDAP}{Service Data Adaptation Protocol}
\newacronym{sdk}{SDK}{Software Development Kit}
\newacronym{sdm}{SDM}{Space Division Multiplexing}
\newacronym{sdma}{SDMA}{Spatial Division Multiple Access}
\newacronym{sdn}{SDN}{Software-defined Networking}
\newacronym{sdr}{SDR}{Software-defined Radio}
\newacronym{seba}{SEBA}{SDN-Enabled Broadband Access}
\newacronym{sgsn}{SGSN}{Serving GPRS Support Node}
\newacronym{sgw}{SGW}{Service Gateway}
\newacronym{si}{SI}{Study Item}
\newacronym{sib}{SIB}{Secondary Information Block}
\newacronym{sinr}{SINR}{Signal to Interference plus Noise Ratio}
\newacronym{sip}{SIP}{Session Initiation Protocol}
\newacronym{siso}{SISO}{Single Input, Single Output}
\newacronym{sla}{SLA}{Service Level Agreement}
\newacronym{sm}{SM}{Streaming Multiprocessor}
\newacronym{smo}{SMO}{Service Management and Orchestration}
\newacronym{smsgmsc}{SMS-GMSC}{\gls{sms}-Gateway}
\newacronym{snr}{SNR}{Signal-to-Noise-Ratio}
\newacronym{son}{SON}{Self-Organizing Network}
\newacronym{sptcp}{SPTCP}{Single Path TCP}
\newacronym{srb}{SRB}{Service Radio Bearer}
\newacronym{srn}{SRN}{Standard Radio Node}
\newacronym{srs}{SRS}{Sounding Reference Signal}
\newacronym{ss}{SS}{Synchronization Signal}
\newacronym{sss}{SSS}{Secondary Synchronization Signal}
\newacronym{st}{ST}{Spanning Tree}
\newacronym{svc}{SVC}{Scalable Video Coding}
\newacronym{tb}{TB}{Transport Block}
\newacronym{tcp}{TCP}{Transmission Control Protocol}
\newacronym{tdd}{TDD}{Time Division Duplexing}
\newacronym{tdm}{TDM}{Time Division Multiplexing}
\newacronym{tdma}{TDMA}{Time Division Multiple Access}
\newacronym{tfl}{TfL}{Transport for London}
\newacronym{tfrc}{TFRC}{TCP-Friendly Rate Control}
\newacronym{tft}{TFT}{Traffic Flow Template}
\newacronym{tgen}{TGEN}{Traffic Generator}
\newacronym{tip}{TIP}{Telecom Infra Project}
\newacronym{tm}{TM}{Transparent Mode}
\newacronym{to}{TO}{Telco Operator}
\newacronym{tr}{TR}{Technical Report}
\newacronym{trp}{TRP}{Transmitter Receiver Pair}
\newacronym{ts}{TS}{Time-Slicing}
\newacronym{tti}{TTI}{Transmission Time Interval}
\newacronym{ttt}{TTT}{Time-to-Trigger}
\newacronym{tx}{TX}{Transmitter}
\newacronym{uas}{UAS}{Unmanned Aerial System}
\newacronym{uav}{UAV}{Unmanned Aerial Vehicle}
\newacronym{udm}{UDM}{Unified Data Management}
\newacronym{udp}{UDP}{User Datagram Protocol}
\newacronym{udr}{UDR}{Unified Data Repository}
\newacronym{ue}{UE}{User Equipment}
\newacronym{uhd}{UHD}{\gls{usrp} Hardware Driver}
\newacronym{ul}{UL}{Uplink}
\newacronym{um}{UM}{Unacknowledged Mode}
\newacronym{uml}{UML}{Unified Modeling Language}
\newacronym{upa}{UPA}{Uniform Planar Array}
\newacronym{upf}{UPF}{User Plane Function}
\newacronym{urllc}{URLLC}{Ultra Reliable and Low Latency Communications}
\newacronym{usa}{U.S.}{United States}
\newacronym{usim}{USIM}{Universal Subscriber Identity Module}
\newacronym{usrp}{USRP}{Universal Software Radio Peripheral}
\newacronym{utc}{UTC}{Urban Traffic Control}
\newacronym{vim}{VIM}{Virtualization Infrastructure Manager}
\newacronym{vm}{VM}{Virtual Machine}
\newacronym{vnf}{VNF}{Virtual Network Function}
\newacronym{volte}{VoLTE}{Voice over \gls{lte}}
\newacronym{voltha}{VOLTHA}{Virtual OLT HArdware Abstraction}
\newacronym{vr}{VR}{Virtual Reality}
\newacronym{vran}{vRAN}{Virtualized \gls{ran}}
\newacronym{vss}{VSS}{Video Streaming Server}
\newacronym{wbf}{WBF}{Wired Bias Function}
\newacronym{wf}{WF}{Waterfilling}
\newacronym{wg}{WG}{Working Group}
\newacronym{wlan}{WLAN}{Wireless Local Area Network}
\newacronym{osm}{OSM}{Open Source \gls{nfv} Management and Orchestration}
\newacronym{pnf}{PNF}{Physical Network Function}
\newacronym{drl}{DRL}{Deep Reinforcement Learning}
\newacronym{mtc}{MTC}{Machine-type Communications}
\newacronym{osc}{OSC}{O-RAN Software Community}
\newacronym{mns}{MnS}{Management Services}
\newacronym{ves}{VES}{\gls{vnf} Event Stream}
\newacronym{ei}{EI}{Enrichment Information}
\newacronym{fh}{FH}{Fronthaul}
\newacronym{fft}{FFT}{Fast Fourier Transform}
\newacronym{laa}{LAA}{Licensed-Assisted Access}
\newacronym{plfs}{PLFS}{Physical Layer Frequency Signals}
\newacronym{ptp}{PTP}{Precision Time Protocol}
\newacronym{lidar}{LiDAR}{Light Detection And Ranging}
\newacronym{dem}{DEM}{Digital Elevation Model}
\newacronym{dtm}{DEM}{Digital Terrain Model}
\newacronym{dsm}{DEM}{Digital Surface Models}
\newacronym{ota}{OTA}{Over-The-Air}
\newacronym{ns}{NS}{Network Slicing}
\newacronym{ne}{NE}{Nash Equilibrium}
\newacronym{hf}{HF}{High Frequency}
\newacronym{noma}{NOMA}{Non-Orthogonal Multiple Access}
\newacronym{sre}{SRE}{Smart Radio Environment}
\newacronym{ris}{RIS}{Reconfigurable Intelligent Surface}
\newacronym{inp}{InP}{Infrastructure Provider}
\newacronym{smf}{SMF}{Slicing Magangement Framework}
\newacronym{nsn}{NSN}{Network Slicing Negotiation}
\newacronym{sms}{SMS}{Slicing MAC Scheduler}
\newacronym{brd}{BRD}{Best Response Dynamics}
\newacronym{dssbr}{DSSBR}{Double Step Smoothed Best Response}
\newacronym{poa}{PoA}{Price of Anarchy}
\newacronym{pos}{PoS}{Price of Stability}
\newacronym{milp}{MILP}{Mixed Integer-Linear Program}
\newacronym{pod}{PoD}{Price of DSSBR}
\newacronym{roc}{ROC}{Radio Overload Control}
\newacronym{ciot}{cIoT}{critical Internet of Things}
\newacronym{embbpr}{eMBB Pr.}{enhanced Mobile BroadBand Premium}
\newacronym{embbbs}{eMBB Bs.}{enhanced Mobile BroadBand Basic}
\newacronym{en}{EN}{Edge Node}
\newacronym{ec}{EC}{Edge Computing}
\newacronym{sp}{SP}{Service Provider}
\newacronym{me}{ME}{Market Equilibrium}
\newacronym{so}{SO}{Social Optimum}
\newacronym{wso}{WSO}{Weighted Social Optimum}
\newacronym{wsn}{WSN}{Wireless Sensor Network}
\newacronym{ps}{PS}{Proportional Sharing}
\newacronym{eg}{EG}{Eisenberg-Gale program}
\newacronym{pe}{PE}{Pareto Efficiency}
\newacronym{nsw}{NSW}{Nash Social Welfare}
\newacronym{ef}{EF}{Envy-Freeness}
\newacronym{sub6}{sub6GHz}{Below 6GHz}
\newacronym{ncr}{NCR}{Network-Controlled Repeater}
\newacronym{nlos}{NLoS}{Non-LoS}
\newacronym{src}{SRC}{Smart Radio Connection}
\newacronym{srd}{SRD}{Smart Radio Device}
\newacronym{cs}{CS}{Candidate Site}
\newacronym{tp}{TP}{Test Point}
\newacronym{fov}{FoV}{Field of View}
\newacronym{nrric}{Near-RT RIC}{Near Real-time RAN Intelligent Controller}
\newacronym{e2ap}{E2AP}{E2 Application Protocol}
\newacronym{e2sm}{E2SM}{E2 Service Model}
\newacronym{nrtric}{Non-RT RIC}{Non-Real-Time Ran Intelligent Controller}
\newacronym{itti}{ITTI}{Inter-task Interface}
\newacronym{bap}{BAP}{Backhaul Adaptation Protocol}
\newacronym{iabest}{IABEST}{Integrated Access and Backhaul Experimental large-Scale Tetbed}
\newacronym{teid}{TEID}{Tunnel Endpoint Identifier}
\newacronym{dlsch}{DL-SCH}{Downlink Shared Channel }
\newacronym{ulsch}{UL-SCH}{Uplink Shared Channel }
\newacronym{opex}{OpEx}{Operational Expenditure}
\newacronym{capex}{CapEx}{Capital Expenditure}
\newacronym{mno}{MNO}{Mobile Network Operator}
\newacronym{mps}{MPS}{Multi-Process Service}
\newacronym{gpusm}{SM}{Streaming Multiprocessor}
\newacronym{llm}{LLM}{Large Language Model}
\newacronym{gi}{GI}{GPU Instance}
\newacronym{ci}{CI}{Compute Instance}
\newacronym{dra}{DRA}{Dynamic Resource Allocation}
\newacronym{admm}{ADMM}{Alternating Direction Method of Multipliers}

\begin{document}

\title{\texorpdfstring{\name}{ARISE}: AI-RAN Infrastructure Sharing\\
       and Elastic Orchestration}

\author{Niloofar~Mohamadi, Reshma~Prasad, Alessandro~Vacca, Stefano~Maxenti,
        Salvatore~D'Oro, Leonardo~Bonati, Antonio~Capone, Michele~Polese,
        and~Tommaso~Melodia%
\thanks{%
N. Mohamadi, L. Bonati, and S. D'Oro are with zTouch Networks, Boston, MA, USA, and Milan, Italy. E-mail: niloofar.mohamadi@ztouchnet.com.
R. Prasad, S. Maxenti, M. Polese, and T. Melodia are with Northeastern University, Boston, MA, USA. A. Vacca and A. Capone are with Politecnico of Milano, Milan, Italy.}%
\thanks{This work was supported by the U.S. NSF under award TI-2449452 and by OUSW(R\&E) through Army Research Laboratory
Cooperative Agreement Number W911NF-24-2-0065. The views and conclusions
contained in this document are those of the authors and should not be
interpreted as representing the official policies, either expressed or implied,
of the Army Research Laboratory or the U.S. Government. The U.S. Government is
authorized to reproduce and distribute reprints for Government purposes
notwithstanding any copyright notation herein.}
}

\IEEEtitleabstractindextext{%
\begin{abstract}
The AI-RAN paradigm envisions shared \gpu infrastructure concurrently serving \gls{ran} and \gls{ai} workloads, unlocking new revenue streams and improving resource utilization. 
However, unregulated \gpu sharing can compromise \gls{ran} reliability, while strict partitioning wastes resources. To address this challenge, we present \name, a full-stack resource management framework for AI-RAN that jointly addresses flexible workload placement and \gpu resource allocation across heterogeneous edge clusters. \name spans all three layers of the resource management stack: (i)~\textit{orchestration}: a modular architecture supporting the end-to-end lifecycle of \gls{ran} and \gls{ai} workloads; (ii)
~\textit{infrastructure sharing}: dynamic, fine-grained, isolation-aware workload multiplexing with a novel sharing mechanism for AI-RAN; and (iii)~\textit{resource allocation}: a fast, near-optimal algorithm for energy-efficient placement. 
We validate \name (i) experimentally, via a prototype on a multi-node \gpu cluster integrated with a private 5G testbed with commercial \glspl{ru} and smartphones; and (ii) at scale, through simulations. Experiments show that \name's infrastructure sharing gives a co-located \gls{llm} a $6.3\times$ larger KV cache and sustains 64 concurrent inference users where baseline \gls{mig} sharing saturates beyond 16, with a $4\times$ larger context window, without degrading \gls{ran} performance, while cutting power consumption by $28$--$44\%$ relative to the \texttt{MostAllocated} Kubernetes scheduler. At scale, \name satisfies workload prioritization and isolation requirements by construction and reduces the number of active servers by $13$--$76\%$ relative to an always-on deployment, depending on the load.

\end{abstract}
\begin{IEEEkeywords}
AI-RAN, GPU sharing, orchestration
\end{IEEEkeywords}}

\maketitle
\IEEEdisplaynontitleabstractindextext
\IEEEpeerreviewmaketitle

\IEEEraisesectionheading{\section{Introduction}\label{sec:intro}}

The rapid evolution of \gls{ai} and the increasing demand for cloud-native \glspl{ran} are driving a fundamental transformation in telco. The concept of AI-RAN is a paradigm shift toward the convergence of networking and computing, enabling shared infrastructure to concurrently support both \gls{ai} and \gls{ran} workloads~\cite{polese2025beyond}. Infrastructure sharing has compelling economic advantages as operators can deploy \gls{ai}-capable, general-purpose infrastructure and monetize idle compute capacity by hosting external \gls{ai} workloads. This innovation is heralded by the AI-RAN Alliance~\cite{airan2024architecture}, which defines three workload categories: \textit{RAN} workloads, the primary tenant of the \ran infrastructure; \textit{AI-for-RAN} workloads, leveraging \gls{ai} to enhance \gls{ran} performance through intelligent resource management, beamforming optimization, and predictive analytics; and \textit{AI-on-RAN} workloads, i.e., \gls{ai} applications functionally unrelated to network operations but providing value-added services to the operator or its users. 

Edge resources are inherently limited~\cite{AI-RAN_Whitepaper_2024}. The proliferation of resource-hungry AI workloads and the rise of agentic \gls{ai} at the edge, following the AI-on-RAN paradigm, will also place growing pressure on \gls{ran} infrastructure, making efficient resource utilization critical~\cite{kundu2025ai,li2025towards}. Unlocking the full potential of AI-RAN therefore requires optimization across every layer of the stack, from (i) leveraging different sharing strategies at the infrastructure level, to expose the full capacity of the hardware, to (ii) the resource allocation layer and the system orchestration, which determine how that capacity is used.
 
On the infrastructure side, \glspl{gpu} have emerged as the de facto compute platform for AI-RAN, as their massively parallel architecture can accelerate both AI workloads and 5G NR \gls{phy} layer processing on shared edge infrastructure~\cite{villa2025x5g}. 
\glspl{gpu} can be shared with different isolation levels and guarantees. At the software level, \gls{ts} alternates workloads over time, granting each exclusive access to the full \gls{gpu} for a time slice; however, context switching makes it unsuitable for \gls{ran} workloads with real-time requirements. \gls{mps} multiplexes kernels from multiple processes to run concurrently on distinct \gls{sm} slices, but provides no guarantees on the resources granted to each process. At the hardware level, \gls{mig} splits a physical \gls{gpu} into multiple hardware-isolated partitions, called \glspl{gi}, each composed of one or more \gls{gpu} slices with dedicated \glspl{sm} and memory and operating as an independent \gls{gpu}. This isolation makes \gls{mig} well suited to \gls{ran} workloads; however, it leaves resources underutilized whenever hosted workloads do not consume their partition's full capacity. 

The second layer, i.e., resource allocation to assign workloads to nodes and GPUs, is particularly challenging in AI-RAN due to workload and compute heterogeneity. RAN workloads have hard real-time deadlines and fronthaul timing constraints with stringent reliability requirements; AI inference is also latency-sensitive, though with softer bounds; and AI training, while demanding substantial processing power, tolerates delay and might have low priority. Moreover, each workload class tolerates only specific sharing strategies; latency-critical RAN functions require hardware-isolated partitions, whereas best-effort training can share compute via software multiplexing, further constraining placement decisions. Left unaddressed, this complexity leads to resource underutilization, motivating an allocation approach that jointly considers all workloads, their requirements, and the available resources.
To truly enable the AI-RAN vision, beyond leveraging diverse sharing strategies and efficient resource allocation, the dynamic nature of the \gls{ran} necessitates an orchestration layer to support the end-to-end lifecycle of workloads (placement, deployment, completion and resource reclamation).

\begin{figure}[t!]
    \centering
    \includegraphics[width=\linewidth]{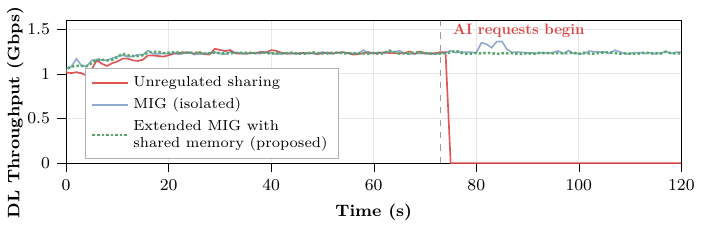}
    \caption{Unregulated GPU sharing vs.\ isolation policies.}
    \label{fig:crash_comparison}
\end{figure}

To highlight the importance of the above challenges and why novel orchestration and sharing solutions tailored to AI-RAN are required, in Fig.~\ref{fig:crash_comparison} we show experimental results obtained on an AI-RAN testbed. We consider a Grace Hopper node equipped with an NVIDIA H100 \gpu. \gpu sharing is based on NVIDIA \mig~\cite{nvidia_mig_vcs} with 2 partitions. We instantiate a \gpu-accelerated \gls{gnb} based on \gls{oai} and the NVIDIA Aerial~\cite{kelkar2021nvidia} stacks on the largest \mig partition (i.e., \textit{3g.48gb}). Despite the 48\:GiB of \gls{gpu} memory available in the slice, the RAN stack only consumes 15\:GiB to deliver 1.2\:Gbps end-to-end throughput. After 57\:s, we instantiate an \gls{llm} on the same partition, which 
crashes the RAN (solid red line). In a second experiment, we deploy the \gls{llm} in the other \mig partition. This ensures workload isolation and throughput at 1.2 Gbps (solid blue line), but does not improve resource efficiency in the first \mig partition, as 33 GiB of GPU memory remain unallocated. 
This shows that (i) accurate workload placement ensures AI-RAN coexistence; and (ii) current data-center \gpu sharing techniques are suboptimal in AI-RAN due to coarse-grained resource allocation. 

\textbf{Related Work.} Prior work on \gpu sharing in the \gls{ran} has studied \glspl{sm} allocation for RAN workloads~\cite{jeon2025performance} and joint scheduling of RAN and AI workloads via \mps~\cite{jin2025end}, but neither addresses orchestration. Others consider \mig as a baseline coexistence solution without addressing efficient resource utilization or orchestration~\cite{polese2025beyond,kundu2025ai,schiavo2024yinyangran}. Several works discuss AI-native RAN architectures~\cite{li2025towards,garcia2021nuberu,hung2025dmmp,wang2025c,li2025rethinking,li2025ai}, yet none consider infrastructure-level orchestration of shared \glspl{gpu}. Some works address the reliability of the \gls{ran} on a shared infrastructure as the incumbent of the infrastructure in \gls{ran} networks~\cite{garcia2021nuberu,lo2024cloudric}. While several studies have investigated efficient resource allocation considering only \gls{ran} workloads~\cite{aslan2025fairric, aslan2024fair} or \gls{ai} workloads~\cite{strati2024orion}, they do not account for the coexistence of \gls{ai} and \gls{ran} workloads.
The O-RAN framework in~\cite{shah2025interplay, shah2025proactive} orchestrates \gls{ai} and \gls{ran} coexistence but is limited to AI-for-RAN and treats \gls{mig} partitions as homogeneous units without fine-grained GPU sharing. Therefore, despite growing interest in AI-RAN coexistence, there remains a need for a holistic orchestration platform supporting multi-cluster resource management with priority-aware workload placement and infrastructure reconfiguration.

\textbf{Our Contribution.} In this paper, we present \name, a full-stack AI-RAN framework which includes mechanisms and solutions for efficient resource management in AI-RAN, spanning all layers of the resource management stack: from infrastructure sharing, through resource allocation, to orchestration and management.
Our main contributions are as follows:
\begin{itemize}
    \item  \textbf{Orchestration}: We introduce \name's orchestrator (Sec.~\ref{sec:architecture}), with a modular service-based architecture managing AI-RAN infrastructure and workload lifecycle. The orchestrator coordinates infrastructure configuration, monitoring, and resource allocation. Without it, the dynamic nature of AI-RAN (fluctuating and elastic workload demands, time-varying resource availability) renders efficient resource management unattainable.
    \item \textbf{Efficient Infrastructure Sharing}: To address the limitations discussed above, we propose a novel infrastructure sharing mechanism for virtualized AI-RAN, based on \mig \glspl{ci} (Sec.~\ref{sec:infra}). This is the finest-grained compute unit into which a \gls{gpu} can be partitioned, with isolation guarantees. Prior to this work, \glspl{ci} could not dynamically be instrumented by the infrastructure management (e.g., Kubernetes) or the AI-RAN orchestrator. 
    \name thus introduces an additional layer of resource isolation on top of \gls{mig} partitioning, allowing compute isolation and shared memory, thereby improving resource utilization.
   By using our strategy, the co-located \gls{llm} gains access to a $6.3\times$ larger KV cache,  {sustains 64 concurrent users where classic \gls{mig} saturates beyond 16,} and enables a $4\times$ larger context window (32K vs.\ 8K tokens) while maintaining the same level of \gls{ran} performance.
    \item \textbf{Resource Allocation Optimization}: We formulate the AI-RAN resource allocation as an energy minimization problem, motivated by the RAN accounting for roughly $80\%$ of total network power consumption~\cite{gsma2024going}.  Unlike the Kubernetes scheduler, which selects a node and a device for a request that each workload has already fixed, our optimizer makes \gls{gpu} sharing itself a decision, taken with a view of the whole cluster rather than by each workload in isolation. Workloads state only their resource and isolation requirements, and the optimizer decides which \gls{mig} partition serves each container, which containers share it, and in which mode it operates. This lets compatible workloads share a partition while each keeps the isolation it requires. Moreover, instead of committing pods sequentially through per-node scoring, it places all workloads of an optimization window jointly and directly minimizes the total power consumption. The requirements of all workloads are therefore satisfied simultaneously, rather than in arrival order where an early placement can block a later one, and with as few active servers as possible. The requirements of \ran and \ai workloads are enforced as constraints of this single problem, which makes our orchestration native to AI-RAN rather than workload-agnostic.
    To the best of our knowledge, our formulation (Sec.~\ref{sec:system}) is the first to jointly optimize per-partition \gpu sharing mode selection, workload placement, and node activation for energy minimization, while supporting multi-container RAN, AI-for-RAN, and AI-on-RAN workloads. The formulation further captures mode-dependent resource constraints, \gls{ci} fragmentation, heterogeneous workload priorities and isolation requirements, and non-disruptive re-optimization of already running workloads.
    We prove that the problem is strongly NP-hard. To meet the strict latency and computational requirements of RAN environments, we further propose a fast hybrid algorithm that empirically achieves near-optimal performance with $20\times$ solve time speedup, making it suitable for large-scale practical deployments.
    \item \textbf{Validation}: We prototype and validate experimentally \name on a multi-node GPU cluster integrated into an end-to-end private 5G infrastructure with commercial \glspl{ru} and smartphones, demonstrating co-located \gls{ran} and \gls{ai} workload operation (Sec.~\ref{sec:simulation-results}). Our experiments show that \name accommodates all workloads while reducing the number of active servers, yielding $28$--$44\%$ power savings compared to the \texttt{MostAllocated} Kubernetes scheduler. We further validate \name at scale via simulations, where workload prioritization and isolation requirements are satisfied by construction, showing that, relative to an always-on deployment, \name reduces the number of active servers by about $75\%$ under light load, $50\%$ under medium load, and $13$--$27\%$ under heavy load in urban and dense urban deployments.
\end{itemize}

\begin{figure}[t!]
    \centering
    \includegraphics[width=1\linewidth]{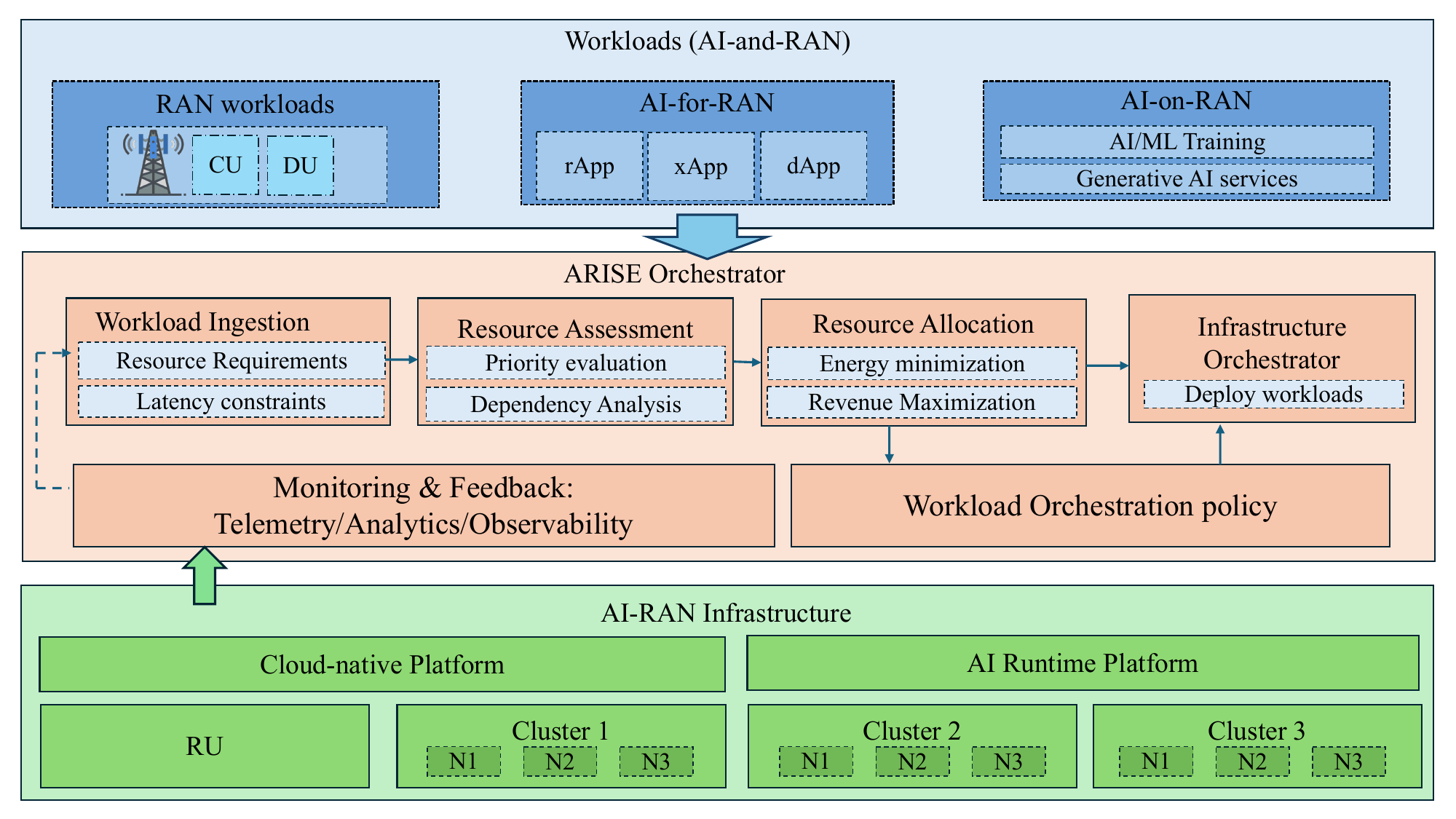}
    \caption{The architecture of \name.}
    \label{fig:process}
\end{figure}

\section{The \texorpdfstring{\name}{ARISE} Architecture} \label{sec:architecture}

As discussed in Sec.~\ref{sec:intro}, the dynamic nature of \gls{ran} environments, the elastic resource demands of AI-RAN workloads, and the diverse requirements of coexisting \gls{ai} and \gls{ran} workloads call for a control plane that orchestrates sharing and resource allocation across the infrastructure. The architecture of \name is illustrated in Fig.~\ref{fig:process} and is designed in alignment with the AI-RAN Alliance reference architecture~\cite{airan2024architecture}.  

The \name orchestrator manages the end-to-end lifecycle of RAN and AI workloads, as well as the underlying infrastructure, through five main building blocks. First, a workload ingestion module that receives and collects requests to deploy \gls{ran} (e.g., \gls{cu} and \gls{du} functions), AI-for-RAN and AI-on-RAN workloads. As we will discuss in Sec.~\ref{sec:system}, each workload request includes resource requirements specifying minimum GPU, CPU, and memory needs. Once collected, workloads to be deployed are ranked based on their importance and assigned a priority. Second, a resource assessment component evaluates available resources as well as the status of running workloads, and determines if certain workloads could be relocated to other nodes/\gpus to free up resources for high-priority workloads (e.g., \ran). Any \gls{gpu} \gls{mig} repartitioning required by the resource assessment is also performed in this step. Third, a resource allocation module computes the workload orchestration policy, specifying which workloads to deploy, their hosting nodes, and which GPUs to use and how they are shared, following the operator's business objectives and priorities (e.g., energy savings as discussed in Sec.~\ref{sec:system}).
Fourth, an Infrastructure Orchestrator manages the underlying infrastructure via zero-touch automation pipelines. Fifth, in the monitoring and feedback block, workloads and the infrastructure are continuously monitored for health checks and maintenance purposes. The collected data serves as feedback for further analytics, completing the end-to-end lifecycle management of the workloads.

Without loss of generality, we consider the case where the optimization cycle runs every $\Delta T$ seconds. This parameter can be updated over time to adapt to workload demand arrival rate and allow \name to adapt to fluctuating demand while maintaining system stability and low energy consumption.

\section{The \texorpdfstring{\name}{ARISE} Infrastructure}
\label{sec:infra}

Modern RAN deployments are increasingly adopting cloud-native principles, with network functions containerized and orchestrated on a shared and abstracted infrastructure. 
As shown in Fig.~\ref{fig:process}, we adopt the same principles in designing \name's cloud-native infrastructure. This provides the environment for the execution of \gls{ran} and \gls{ai} workloads, as well as declarative methods for configuring the infrastructure as a service. 

Next, we present a novel \gls{gpu} sharing mechanism for cloud-based environments, which adds an additional isolation layer on top of state-of-the-art approaches, increasing compute capacity without performance impairment.
Sec.~\ref{sec:exp-ci} will experimentally demonstrate its effectiveness in Kubernetes, the de-facto standard in cloud-native deployments.

In Kubernetes, \gpu resources are exposed via the NVIDIA GPU Device Plugin, and NVIDIA's \gls{dra} feature (\texttt{k8s-dra-driver-gpu}) is used to (i) expose available \mig \emph{GI} partitions as \texttt{Resource\-Slices}; (ii) statically repartition the \gpu with different \mig profiles; (iii) allow workloads to claim \gpu partitions via \texttt{ResourceClaims}; and (iv) configure desired \gpu sharing policies (e.g., \mps or \ts) for each \mig \emph{GI} partition. 

\subsection{Cloud-Native Dynamic \texorpdfstring{\mig \gls{ci}}{MIG CI}} \label{sec:mig-ci}
Reliability and isolation are essential for \gls{ran} workloads as the incumbent in AI-RAN. To address the weak guarantees of \gls{mps} and \gls{ts} and the underutilization of \gls{mig} (Sec.~\ref{sec:intro}), we leverage \mig \gls{ci}, the most granular \gls{gpu} compute unit. Each \mig \gls{gi} partition is mapped to multiple \glspl{ci}, with dedicated \glspl{sm} but shared memory. However, this is not available in NVIDIA's \gls{dra}.  
In this context, \name (i) provides a novel \gpu sharing policy that leverages a new \texttt{\mig-CI} device type, decoupling the CI lifecycle from the \gls{gi} lifecycle; and (ii) extends the NVIDIA \gls{dra} plugin to operationalize it in practice.  In this way, we can ensure \gls{sm} isolation across \glspl{ci} within the same \gls{gi} while allowing selected \glspl{ci} to share the \gls{gi}-dedicated memory. 
The DRA plugin identifies existing \glspl{gi} and remaining \gls{ci} capacity via NVML, and advertises each available \gls{ci} slot as an independently schedulable resource. On pod allocation, it creates \glspl{ci} dynamically; on release, it destroys them and republishes the updated capacity to the Kubernetes scheduler. 
This represents a flexible, dynamic, and powerful sharing solution, providing \emph{dynamic} workload isolation at the \gls{sm} level with shared memory for improved resource efficiency. 

Our \texttt{\mig-CI} extension operates as follows (Fig.~\ref{fig:mig-ci-lifecycle}):

\begin{figure}[t]
\centering
\includegraphics[width=.9\columnwidth]{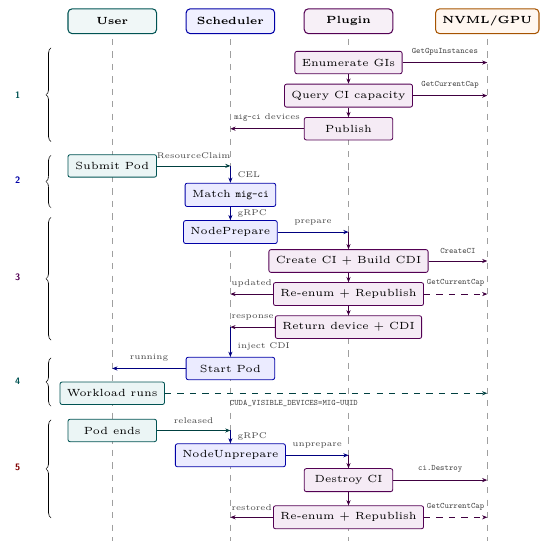}
\caption{Dynamic CI lifecycle. Solid lines represent synchronous calls, dashed lines represent asynchronous callbacks.}
\label{fig:mig-ci-lifecycle}
\end{figure}

\textit{Stage 1: Enumerate.} A new \texttt{enumerate\-Gpu\-Instances()} function discovers available \gls{ci} slots on active \glspl{gi}.
Each MIG device is queried for its \glspl{gi}, and each \gls{gi} is queried for existing and potential \gls{ci} configurations. Free slots are published as independent \texttt{\mig-CI} devices in the \texttt{ResourceSlice} that can be claimed via \texttt{ResourceClaim}. 

\textit{Stage 2: Schedule.}~If a pod claims a \texttt{\mig-CI} device via DRA, the Kubernetes scheduler matches the request against all CIs from Stage~1 and selects a matching CI on a node.

\textit{Stage 3: Allocate.}~The scheduler issues a \texttt{NodePrepare} plugin call on the selected node. The plugin locates the parent GI and calls \texttt{gi.CreateComputeInstance()} to instantiate the CI via NVML, then resolves the new CI's UUID. It prepares the container device mappings, stores metadata in a \texttt{CreatedCIs} checkpoint for restart recovery, and re-enumerates \texttt{ResourceSlice} to reflect the reduced capacity.

\textit{Stage 4: Execute.}~The container runtime applies the device mappings and starts the pod. The workload sees only its assigned CI device and runs within the compute boundaries of that CI and the memory boundaries of the parent GI.

\textit{Stage 5: Release.}~On pod termination, a \texttt{NodeUnprepare} call retrieves the CI handle via NVML and calls \texttt{ci.Destroy()}, freeing compute resources within the parent GI. Re-enumeration restores the available CI capacity, allowing new workloads to use freed slots immediately.

\textbf{Remark:}~
When allocating multiple CI slices to the same workload, the selected CIs must be contiguous. 
For example, consider a \gls{gi} with seven \gls{ci} slices indexed from 1 to 7. 
If \gls{ci} slice 3 is already in use, the remaining CI slices are split into two contiguous groups: \{1,2\} and \{4,5,6,7\}. 
Therefore, for \gls{gi} partitions with one or more \gls{ci} slices already in use, the remaining \gls{ci} slices are organized into disjoint groups.



\section{The \texorpdfstring{\name}{ARISE} Resource Allocation} \label{sec:system}

\begin{figure}[t!]
    \centering
    \includegraphics[width=.72\linewidth]{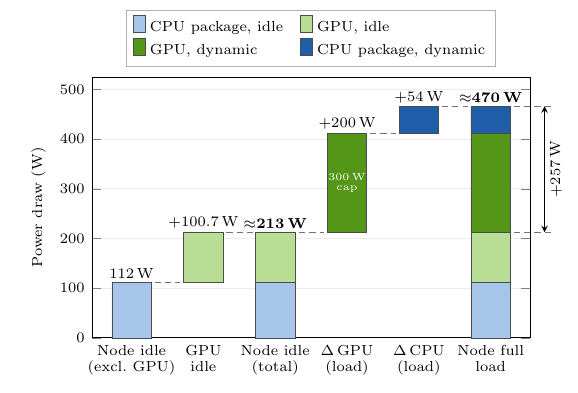}
    \caption{The power consumption of an idle and full-load server.}
    \label{fig:power-waterfall}
\end{figure}

We now focus on \name's resource allocation and describe its optimization engine. 
To better understand the need for energy-savings features in AI-RAN deployments, Fig.~\ref{fig:power-waterfall} shows the measured power consumption of a server equipped with a single NVIDIA A100 GPU, at idle and under full load. 
In the full-load experiment, stress tests are applied concurrently to the CPU, the DRAM, and the GPU, such that the GPU operates at its $300\,\mathrm{W}$ power cap, CPU utilization reaches $97\%$, and $81\%$ of the node memory is occupied; this captures the power drawn when all resources of the node are saturated. Two observations follow. First, the idle power ($\approx 213\,\mathrm{W}$) accounts for nearly half (45\%) of the full-load power ($\approx 470\,\mathrm{W}$). A powered-on server with its attached GPU therefore incurs a substantial energy cost regardless of the amount of useful work it performs. Second, the dynamic power is dominated by the GPU, which contributes approximately $200\,\mathrm{W}$ of the $257\,\mathrm{W}$ increase from idle to full load ($78\%$).

These observations motivate minimizing the number of active servers. In a data center with  a large number of servers, consolidating workloads onto as few servers as possible eliminates the idle power of the remaining ones, i.e., power that does not contribute to any workload and is spent solely on keeping the servers operational. An allocation strategy that provides each workload with the resources required to guarantee its \gls{sla}, while minimizing the number of active servers, can therefore yield considerable power savings \cite{shi2016cost,pakbaznia2009minimizing}. 


\subsection{Infrastructure Model}
The infrastructure is modeled as a heterogeneous computing environment with multiple clusters, each consisting of servers (or nodes)\footnote{In the remainder, we use the terms node and server interchangeably.} equipped with shareable \glspl{gpu}. 
Let $\pazocal L = \{1 \ldots L\}$ be the set of clusters and $\pazocal N_l = \{1 \ldots N_l \}$ denote the set of nodes in cluster $l \in \pazocal L$. 
Each node $(l,n)$ is equipped with multiple resource types, including CPU cores, memory and GPUs. The binary selection variable \( \theta_{l,n} \in \{0,1\} \) indicates whether node \( n \) in cluster \( l \) is active (\( \theta_{l,n} = 1 \)) or inactive (\( \theta_{l,n} = 0 \)), and  $\boldsymbol{\theta}=(\theta_{l,n})_{l \in \pazocal L, n\in\pazocal N_l}$. As mentioned in Sec.~\ref{sec:infra}, in \name we consider the case where each \gpu is partitioned using \mig to ensure isolation across workloads and consider \glspl{ci} as the minimum compute sharing unit for each MIG partition where each partition can be shared in either \gls{mps} or \gls{ts} mode, or exclusively assigned to a single workload. 
We define the set $\pazocal{P}_{l,n} = \{1, \ldots, p_{l,n}\}$ to denote the set of MIG partitions on node $n$ in cluster $l$, where 
$\mathbf{P}=(p_{l,n})_{l\in\mathcal{L}, n\in\mathcal{N}}$ is the MIG partition matrix and each element $p_{l,n}$ represents the number of MIG partitions available on node $(l,n)$.\footnote{If the node has multiple \gpus available, $p_{l,n}$ includes all partitions available on all \gpus. Moreover, if a \gpu does not support \mig partitions, we set $p_{l,n}=1$, i.e., the \gpu exposes a single partition.}  
As mentioned in the remark of Sec.~\ref{sec:mig-ci}, the set of available CI slices varies according to the current CI allocation status on each \mig partition. To account for this constraint, for \gls{gi} partitions that already have at least one \gls{ci} slice in use and are considered for hosting additional workloads, we define the matrix
$
\mathbf{C} = \left(c_{l,n,p}\right)_{l \in \mathcal{L},\, n \in \mathcal{N},\, p \in \mathcal{P}}
$
to represent the total number of contiguous \gls{ci} groups into which the \gls{ci} resources are divided. We further introduce the set $\pazocal C_{l,n,p} = \{1,\ldots, c_{l,n,p} \}$, representing the contiguous \gls{ci} groups within partition $p_{l,n}$.

Let $\mathcal{T}=\{\mathrm{MIG-SM},\mathrm{MIG-MEM},\mathrm{CPU},\mathrm{MEM}\}$ be the set of available resource types. 
The total amount of CPU and memory resources on node $(l,n)$ are $R^{\mathrm{CPU}}_{l,n}$ and $R^{\mathrm{MEM}}_{l,n}$, while the amounts of \glspl{sm} and memory on each partition $p_{l,n}$ are $R^{\mathrm{MIG-SM}}_{l,n,p}$ and $R^{\mathrm{MIG-MEM}}_{l,n,p}$, respectively. The power consumption of each server is modeled as the sum of an idle component and a dynamic component. The idle component is the power required to keep the server operational when no workload is running on it, and is given by
$P_{l,n}^{\mathrm{idle}} = P_{l,n}^{\mathrm{idle\text{-}GPU}} + P_{l,n}^{\mathrm{idle\text{-}server}}$ for the node $n$ in cluster $l$,
where $P_{l,n}^{\mathrm{idle\text{-}server}}$ is the power required to keep the server itself up and running, and $P_{l,n}^{\mathrm{idle\text{-}GPU}}$ is the idle power of the \gpu attached to it. The dynamic component is the additional power drawn as a result of the resources used by the workloads. When workload $j$ is deployed on node $n$ in cluster $l$, its dynamic power consumption is defined as
$P_{j,l,n}^{\mathrm{DYN}} = f_{l,n}^{\mathrm{GPU}}\big(\bar{r}_{j}^{\mathrm{MIG\text{-}MEM}}, \bar{r}_{j}^{\mathrm{MIG\text{-}SM}}\big) + f_{l,n}^{\mathrm{Server}}\big(\bar{r}_{j}^{\mathrm{MEM}}, \bar{r}_{j}^{\mathrm{CPU}}\big)$,
where  $f_{l,n}^{\mathrm{Server}}$ is the dynamic power of the system resources, namely the CPU and main memory, as a function of their utilization~\cite{6570721}, $f_{l,n}^{\mathrm{GPU}}$ is the dynamic power of the \gpu as a function of the \gpu memory and compute resources (\gls{sm}) in use~\cite{kandiah2021accelwattch}, and
$\bar{r}_{j}^{\mathrm{x}} = \sum_{i\in\pazocal{N}^{\textrm{cont}}_j} r_{i,j}^{\mathrm{x}}$
is the total amount of resource $\mathrm{x} \in \mathcal{T}$ requested by the containers of workload $j$. Both functions are hardware- and vendor-specific, and a large body of work has addressed their modeling and calibration, using either analytical power models or software-based measurement interfaces~\cite{kandiah2021accelwattch, raffin2024dissecting,6570721}. In this work, we assume that $f_{l,n}^{\mathrm{Server}}$ and $f_{l,n}^{\mathrm{GPU}}$ are known for the deployed hardware.
It is essential to account for the power required to transition servers from their current states to the active state. In particular, servers may be completely powered off or placed in low-power states (e.g., sleep states) to reduce energy consumption. Accordingly, we define $P_{l,n}^{\mathrm{ON}}$ as the power required to bring node $n$ in cluster $l$ to the active state from its current state. Specifically, if a server is completely powered off, the power required to activate it is equivalent to its idle-state power, i.e., $P_{l,n}^{\mathrm{ON}} = P_{l,n}^{\mathrm{idle}}$. For servers operating in low-power states, such as processor P-states or C-states, the power required to bring them back to the active state is lower. We denote this transition power by $P_{l,n}^{\mathrm{S}}$, where $P_{l,n}^{\mathrm{ON}} = P_{l,n}^{\mathrm{S}}$, and $P_{l,n}^{\mathrm{S}} \ll P_{l,n}^{\mathrm{idle}}$. Finally, for servers that are already active, no additional power is required to bring them into the active state, and thus $P_{l,n}^{\mathrm{ON}} = 0$.

Currently, available \gpu sharing technologies do not support real-time reconfiguration of \mig GI. For this reason, within each optimization window $\Delta T$, we assume that \mig partitions are pre-configured and fixed. Also, since the same \mig partition can operate in one mode only at the same time, we define a mode selection vector $\textbf{mod}_{l,n,p} = [\text{mod}_{l,n,p}^{\mathrm{EXC}}, \text{mod}_{l,n,p}^{\mathrm{MPS}}, \text{mod}_{l,n,p}^{\mathrm{TS}},
\text{mod}_{l,n,p}^{\mathrm{CI}}]^\top \in \{0,1\}^4,$
 for each \mig partition $p$ on node $n$ in cluster $l$ to indicate in which mode they are operating.
 
\subsection{Workload Definition and Model} \label{workload-definition-model}

Without loss of generality, we assume that each workload is deployed as a pod with multiple containers. Let $\pazocal N_{pod}$ be the set of all workloads (e.g., \gls{ran}, AI-for-RAN and AI-on-RAN) submitted to \name for deployment within each optimization window $\Delta T$, where pod $j\in\pazocal N_{pod}$ consists of $N^{cont}_{j}$ different containers with each container $i \in \pazocal N^{\text{cont}}_{j} $. Each workload $j$ also specifies the amount of resources required to execute each of its containers. Specifically, $r^{\mathrm{MIG-SM}}_{i,j}$ and $r^{\mathrm{MIG-MEM}}_{i,j}$ represent the minimum amount of \glspl{sm} and \gpu memory required by container $i$ in pod $j$, while $r^{\mathrm{CPU}}_{i,j}$ and $r^{\mathrm{MEM}}_{i,j}$ represent the amount of CPU and memory resources required on the host machine by the workload, respectively. 

To model each workload's isolation and sharing requirements on \gls{mig} partitions, we assume that each workload $j$ has a binary indicator matrix capturing the sharing mode it requests. The \name orchestrator is in charge of guaranteeing that a workload is deployed only if we can allocate a partition that matches the requested sharing and isolation mode, with the exclusive mode providing both memory and compute isolation, \gls{ci} mode providing compute isolation with shared memory, and \gls{mps} and \gls{ts} providing no isolation guarantees. We define the isolation mode as $\boldsymbol{\sigma}_{j} = (\boldsymbol{\sigma}_{i,j})_{i \in \pazocal N^{\text{cont}}_{j}}$ with $\boldsymbol{\sigma}_{i,j} = [\sigma_{i,j}^{\mathrm{EXC}}, \sigma_{i,j}^{\mathrm{MPS}}, \sigma_{i,j}^{\mathrm{TS}}, \sigma_{i,j}^{\mathrm{CI}}]^\top 
\in \{0,1\}^4$ such that $\sigma_{i,j}^{\mathrm{EXC}} + \sigma_{i,j}^{\mathrm{MPS}} + \sigma_{i,j}^{\mathrm{TS}}+ \sigma_{i,j}^{\mathrm{CI}}\leq 1$ to ensure that at most one mode is selected.
  We also define a binary indicator $\rho_j \in \{0,1\}$ to identify workloads $j$ that have high priority ($\rho_j=1$) or low priority ($\rho_j=0$). In \name, priority is useful to identify admission preferences. For example, a workload with $\rho_j=1$ must be deployed within the current optimization window. Low-priority workloads are instead deployed opportunistically, i.e., by default only when already active nodes have spare capacity, and those that are not deployed are carried over to the next optimization window $\Delta T$. The fraction of low-priority workloads that is deployed can be tuned through a reward term in the objective of the power minimization problem (Sec.~\ref{power-minimization-problem}). In this work, \ran workloads have the highest priority, and we therefore set $\rho_j = 1$ for them. The formulation itself remains general, since any workload can be marked as high priority through $\rho_j$; throughout the paper, however, high-priority workloads refer to \ran workloads.

To summarize, each workload deployment request $j\in\pazocal N_{pod}$ can be expressed as the tuple $(N^{cont}_{j},\mathbf{r}_{j}, \boldsymbol{\sigma}_{j},\rho_j)$, where $\mathbf{r}_{j}=(r_{i,j})_{i \in \pazocal N^{cont}_{j}}$ is the resource demand matrix.

\subsection{Formulating the Orchestration Problem} \label{constraints}

To capture allocation of workloads across nodes and their resources, we use the variable $y_{i,j,l,n,p,c} \in \{0,1\}$, where $p$ represents the selected \mig partition within node $n$ of cluster $l$, and $(i,j)$ represents the workload's pod $j$ and its $i$-th container, $c$ also serves as the index for contiguous \gls{ci} groups for \mig partitions that are already operating in \gls{ci} mode.
For \mig partitions that do not support the \gls{ci} mode, this index is set to $1$. The complete workload allocation decision is $\mathbf{y}=(y_{i,j,l,n,p,c})_{i \in \pazocal N^{\text{cont}}_{j}, j\in\mathcal{N}_{pod}, l\in\mathcal{L}, n \in \mathcal{N},\, p \in \mathcal{P}, c\in \pazocal C_{l,n,p}}$. We also define $\bar{y}_{i,j,l,n,p}=\sum_{c\in\pazocal C_{l,n,p}} y_{i,j,l,n,p,c}$, which indicates whether container $i$ of pod $j$ is placed on partition $p$ of node $(l,n)$.


\subsubsection{System and Workload Constraints}
In order to guarantee the proper execution of all workloads and satisfy their minimum resource requirements, we need to guarantee that \gpu and host machine resources (whose types are defined in $\mathcal{T}$) are not exhausted. For this reason, we introduce the following constraints. The GPU memory constraint for each \gls{mig} partition $\forall l \in \pazocal L ,n \in \pazocal N_l, p \in \pazocal P_{l,n}$ must satisfy:
\begin{align} \label{memory-gpu}
    &\sum_{j\in\pazocal N_{pod}} \sum_{i\in\pazocal N^\textrm{cont}_j} \bar{y}_{i,j,l,n,p} \cdot r^{\mathrm{MIG-MEM}}_{i,j} \!\leq\! \theta_{l,n} \!\cdot\! R^{\mathrm{MIG-MEM}}_{l,n,p}
\end{align}
While memory is pre-allocated (e.g., \glspl{llm} are pre-loaded in memory even if they do not execute), \gls{sm} utilization depends on which modality (e.g., \mps, \ts, EXC,  or \gls{ci}) is being assigned to the specific \mig partition. Specifically, if partition $p$ in $(n,l)$ is such that $\text{mod}_{l,n,p}^\mathrm{TS}= 1$ or $\text{mod}_{l,n,p}^\mathrm{EXC}= 1$, the constraint on \gls{sm} utilization is formalized as:
\begin{align} \label{sm-ts}
    &  y_{i,j,l,n,p,c} \cdot r^{\mathrm{MIG-SM}}_{i,j} \leq \theta_{l,n} \cdot R^{\mathrm{MIG-SM}}_{l,n,p} 
\end{align}
\noindent
while the same constraint takes the following form when the partition operates in \mps mode (i.e., $\text{mod}_{l,n,p}^\mathrm{MPS}= 1$)
\begin{align} \label{sm-mps}
    &  \sum_{j\in\pazocal N_{pod}} \sum_{i\in\pazocal N^\textrm{cont}_j} \bar{y}_{i,j,l,n,p} \cdot r^{\mathrm{MIG-SM}}_{i,j} \leq \theta_{l,n} \cdot  R^{\mathrm{MIG-SM}}_{l,n,p} 
\end{align}
Since $\text{mod}_{l,n,p}^{\delta}$ is a decision variable, mode-dependent constraints such as \eqref{sm-mps} are enforced through the standard big-M technique, i.e., by adding $M\cdot(1-\text{mod}_{l,n,p}^{\mathrm{MPS}})$ to their right-hand side, so that they are active only in the corresponding mode and the formulation remains linear.

\glspl{sm} constraints for \gls{mig} partitions in \gls{ci} mode need to account for the fact that only a limited set of configurations is feasible as \glspl{ci} are available exclusively in discrete values. In more detail, for each \gls{mig} partition, the \gls{ci} slice capacity corresponds to a fraction \( N_{l,n,p} \) of the total \glspl{sm} capacity \( R_{l,n,p}^{\text{MIG-SM}} \), such that
$R_{l,n,p}^{\text{MIG-SM-CI}} =\frac{R_{l,n,p}^{\text{MIG-SM}}}{N_{l,n,p}}$.
Therefore, for workloads requesting \gls{ci}s from a given MIG partition, the requested number of SMs must be converted into an equivalent number of \gls{ci} slices. Specifically, the number of \gls{ci} slices required to satisfy a workload requesting \( r_{i,j}^{\text{MIG-SM}} \) SMs is computed as
$n_{i,j,l,n,p}^{\text{CI}} = \Big\lceil \frac{r_{i,j}^{\text{MIG-SM}}}{R_{l,n,p}^{\text{MIG-SM-CI}}}  {\Big\rceil}.$
The ceiling operator ensures that the workload is never allocated fewer SMs than it requests.
To account for fragmentation in MIG partitions already operating in CI mode, where an occupied middle CI slice divides the remaining slices into disjoint contiguous groups, we define $\bar{N}_{l,n,p,c}$ as the number of available CI slices in the contiguous group $c$ of MIG partition $p$. The resource constraint for \texttt{\mig-CI} partitions is given by:
\begin{align} \label{sm-ci}
    &  \sum_{j\in\pazocal N_{pod}} \sum_{i\in\pazocal N^\textrm{cont}_j} y_{i,j,l,n,p,c} \cdot n_{i,j,l,n,p}^{\text{CI}} \cdot \sigma^{\text{CI}}_{i,j}  \leq \theta_{l,n} \cdot \bar N_{l,n,p,c} 
\end{align}
Note that $|\pazocal C_{l,n,p}| = 1$ for \mig partitions not in \texttt{\mig-CI} mode.

Given that CPU and memory resources are shared across all GPU partitions, the following constraints must hold:
\begin{align} 
    &\sum_{p\in\pazocal P_{l,n}}\sum_{j\in\pazocal N_{pod}} \sum_{i\in\pazocal N^\textrm{cont}_j} \bar{y}_{i,j,l,n,p}\cdot r^{\mathrm{MEM}}_{i,j} \leq \theta_{l,n} \cdot R^{\mathrm{MEM}}_{l,n} \label{mem}\\
    &  \sum_{p\in\pazocal P_{l,n}}\sum_{j\in\pazocal N_{pod}} \sum_{i\in\pazocal N^\textrm{cont}_j} \bar{y}_{i,j,l,n,p} \cdot r^{\mathrm{CPU}}_{i,j} \leq \theta_{l,n} \cdot R^{\mathrm{CPU}}_{l,n} \label{cpu} 
\end{align}

As discussed before, each partition $p$ on node $n$ in the cluster $l$ can only be in one GPU sharing mode. That is
\begin{align} \label{mod-eq-1}
   \sum_{\delta \in \Delta} \text{mod}_{l,n,p}^\delta= 1  \quad \forall l \in \pazocal L ,n \in \pazocal N_l, p\in\pazocal P_{l,n}
\end{align}
\noindent
with $\Delta=\{\mathrm{EXC},\mathrm{TS},\mathrm{MPS},\mathrm{CI}\}$. 
Furthermore, for each workload $(i,j)$ assigned to \mig partition $p$ on node $n$ in cluster $l$, the mode of the MIG partition the workload is assigned to should be compatible with the requested mode of the workload. This is formulated as follows:
\begin{align} \label{mod-compatible}
    &\hspace{10mm} {y}_{i,j,l,n,p,c}  \leq \sum_{\delta \in \Delta} \text{mod}_{l,n,p}^\delta \cdot \sigma_{i,j}^\delta
\end{align}
To ensure that a \mig partition is allocated to one workload only if the partition is used in exclusive access mode, for all $l \in \pazocal L, n \in \pazocal N_l,$ and $p\in\pazocal P_{l,n}$, we add the following constraint:
\begin{align} \label{max-workloads}
&\sum_{j\in\pazocal N_{pod}} \sum_{i\in\pazocal N^\textrm{cont}_j} \bar{y}_{i,j,l,n,p}\leq 1 + (U_{l,n,p}^{\textrm{max}}-1)\cdot (1 -\text{mod}_{l,n,p}^{\mathrm{EXC}})
\end{align}
\noindent
where $U_{l,n,p}^{\textrm{max}}$ is the maximum number of workloads that can be deployed on \gls{mig} partition  $p$ in sharing mode.  
For each workload $j \in \pazocal N_{pod}$, we also need to ensure that all of its containers are placed on the same node. We define a pod selection auxiliary variable $s_{j,l,n} \in \{0,1\}$ to indicate the selected node $n$ in cluster $l$ for pod $j$, and let $\mathbf{s}=(s_{j,l,n})_{j \in \pazocal N_{pod}, l\in\mathcal{L}, n\in\mathcal{N}_l}$. To ensure container co-location, and that each container is deployed only once, we define the following constraints, respectively:
\begin{align} 
 &\hspace{-1mm}\sum_{p \in \pazocal P_{l,n}}  \sum_{i \in \pazocal N^{\text{cont}}_{j}} {\bar{y}_{i,j,l,n,p}}  = N^\textrm{cont}_j \cdot s_{j,l,n} \label{pod-constratints}\\
 & \hspace{-1mm} \sum_{l\in \pazocal L} \sum_{n\in \pazocal N_l} \sum_{p \in \pazocal P_{l,n}} \bar y_{i,j,l,n,p} \leq 1 \label{container-constratint} 
\end{align}
\noindent
To ensure that workloads requiring immediate deployment are always placed, we impose the following for all  $j \in \mathcal{N}_{pod}$:
\begin{equation} \label{pod-same-location}
 \sum_{l\in \pazocal L} \sum_{n\in \pazocal N_l} s_{j,l,n} \geq \rho_j
 \qquad\text{and}\qquad
 \sum_{l\in \pazocal L} \sum_{n\in \pazocal N_l} s_{j,l,n} \leq 1 .
\end{equation}
 { Beyond compute resources, networking is a key consideration when placing RAN workloads. The O-RAN 7.2x fronthaul carries eCPRI traffic over Ethernet under stringent timing and synchronization requirements~\cite{oran-wg4-cus,oran-wg4-mp}. In practice, the server hosting the DU must therefore be equipped with a 25\,GbE-class NIC that supports hardware-timestamped PTP and SyncE, together with a kernel-bypass datapath; if the DU and RU are not directly connected, a fronthaul-grade, PTP-aware switch is also required.
Networking is equally relevant for AI workloads. To offer SLA-based AI services, an \gls{mno} must meet end-to-end latency targets, and this latency comprises not only the processing time but also the network and data-transfer delay. This is particularly critical for physical AI: unlike conventional AI systems, which operate on disembodied data, embodied agents such as robots, autonomous vehicles, and extended reality (XR) devices run closed perception--communication--action (PCA) loops, so communication performance directly affects physical behavior, control stability, and task success~\cite{sajid2026empowering}.
Consequently, in a data center with heterogeneous hardware and networking, the connectivity a workload requires may be available only on a subset of nodes. We therefore translate such networking requirements into node-dependency constraints: for example, a workload that requires a particular NIC or switch capability is restricted to the nodes that provide it.  }

 {Scaling up \gls{ran} workloads such as the \gls{du} poses an additional challenge. \gls{du} hosts carry PTP-synchronized fronthaul NICs, and powering these nodes down and back up incurs boot, synchronization, and container-startup delays. Workloads that require immediate deployment cannot tolerate these delays and must therefore be placed either on nodes that are already active or on nodes held in a sleep mode from which they can resume quickly, which can also be considered the set of node-dependency constraints.}

 {To this end, we define a set $\mathcal{G}^{\text{Loc}}$ as the set of all pods with location dependencies. Each pod $j \in \mathcal{G}^{\text{Loc}}$ has a set of eligible nodes $\mathcal{G}_j$ on which it can be deployed, and therefore cannot be deployed on any other node:
\begin{align} \label{node-dependency}
\sum_{(l,n)\notin \mathcal{G}_j}   s_{j,l,n}  = 0  \quad  \forall j \in \mathcal{G}^{\text{Loc}}.
\end{align}
The rationale for formulating the constraint in \eqref{node-dependency} such that a workload cannot be deployed on nodes that are not selected for it is to properly account for optional workloads that do not require mandatory deployment. In this context, an optional workload may or may not be assigned to the selected nodes, reflecting its non-mandatory nature. In addition to capturing networking requirements, constraint~\eqref{node-dependency} serves two further purposes. The first is isolating \ran workloads from \ai workloads: an \gls{mno} may choose to partition its data center into nodes dedicated to \ran workloads and nodes dedicated to \ai workloads, in which case \eqref{node-dependency} enforces this partitioning by restricting each \ai workload to the \ai-dedicated nodes. The second is data privacy: some inference workloads must be deployed on nodes at a specific location, for example where the data they process resides, and \eqref{node-dependency} restricts their placement accordingly. }


\subsubsection{Pre-Assessment Phase}
 {The pre-assessment phase performs the initial evaluation of workloads and available resources, determining which workloads enter the optimization engine. If the available resources cannot accommodate the new mandatory workloads (e.g., \gls{ran}), this phase identifies deployed workloads that can be relocated or drained, such as optional workloads admitted in previous cycles when resources were available. Relocatable workloads are added to the set of workloads to be placed, and their occupied resources are treated as free in the optimization problem; drained workloads are shut down, releasing their resources. If all new workloads are optional, i.e., $\rho_j = 0,\ \forall j \in \pazocal N_{pod}$, \name decides whether to deploy them immediately or defer them based on its predictions. All these decisions are governed by \gls{mno}-defined policies or network traffic forecasts from the prediction engine. }

At the beginning of each optimization cycle, we identify the set $\mathcal{N}_{pod}^{\mathrm{OLD}}$ of workloads that are already executing on the infrastructure. We use $y^{\mathrm{OLD}}_{i,j,l,n,p,c}\in\{0,1\}$ to indicate if  {container $i$ of workload $j$ is} still running on partition $p$ on node $(l,n)$, with $\bar{y}^{\mathrm{OLD}}_{i,j,l,n,p} = \sum_{c\in\pazocal C_{l,n,p}} y^{\mathrm{OLD}}_{i,j,l,n,p,c}$.

If $\mathcal{N}_{pod}^{\mathrm{OLD}}\neq \emptyset$, we use $\text{mod}_{l,n,p}^{\delta,\mathrm{OLD}}\in\{0,1\}$ for $\delta\in\Delta$ to identify the \gpu sharing mode currently used on partition $p$ and add the constraint \eqref{previous-mode} to guarantee that the sharing mode remains the same during optimization (recall that any mode update requires that no workloads run on the \gpu):
\begin{equation} \label{previous-mode}
    \text{mod}_{l,n,p}^{\delta,\mathrm{OLD}} = \text{mod}_{l,n,p}^{\delta}
\end{equation}
Moreover, when $\mathcal{N}_{pod}^{\mathrm{OLD}}\neq \emptyset$, we account for resources already allocated to existing workloads and, before the optimization cycle starts, we update the available partition-level (\gpu memory and \glspl{sm}, $\beta \in \{\mathrm{MIG\text{-}MEM}, \mathrm{MIG\text{-}SM}\}$) and node-level (CPU and system memory, $\gamma \in \{\mathrm{CPU}, \mathrm{MEM}\}$) resources as follows:
\begin{align*}
    R^{\beta}_{l,n,p} &\leftarrow R^{\beta}_{l,n,p}
    - \sum_{j \in \mathcal{N}^{\mathrm{OLD}}_{pod}}
      \sum_{i \in \mathcal{N}^{\mathrm{cont}}_j}
      \bar{y}^{\mathrm{OLD}}_{i,j,l,n,p} \cdot r^{\beta}_{i,j}, \\
    R^{\gamma}_{l,n} &\leftarrow R^{\gamma}_{l,n}
    - \sum_{p \in \pazocal P_{l,n}}
      \sum_{j \in \mathcal{N}^{\mathrm{OLD}}_{pod}}
      \sum_{i \in \mathcal{N}^{\mathrm{cont}}_j}
      \bar{y}^{\mathrm{OLD}}_{i,j,l,n,p} \cdot r^{\gamma}_{i,j}.
\end{align*}
However, when the mode is $\delta=\mathrm{TS}$, the \gls{sm} resources remain unchanged ($R^{\mathrm{MIG\text{-}SM}}_{l,n,p} \leftarrow R^{\mathrm{MIG\text{-}SM}}_{l,n,p}$).

\subsubsection{Power Minimization Problem} \label{power-minimization-problem}
 {To minimize the power consumption associated with deploying a batch of workloads across servers in AI-RAN networks, we formulate an optimization problem as follows:}
 {
\begin{align}
P_m: \underset{\substack{\{\mathbf{y}, \mathbf{s}, \boldsymbol{\theta},\textbf{mod}_{l,n,p}\}}}{\text{Minimize}}
& \sum_{l\in \pazocal L} \sum_{n\in \pazocal N_l} (\theta_{l,n} \cdot P_{l,n}^{\mathrm{ON}}  + \hspace{- 0.2 cm}\sum_{j\in\pazocal N_{pod}} s_{j,l,n} \cdot P_{j,l,n}^{\mathrm{DYN}}\nonumber \\
&  + \sum_{j\in\pazocal N_{pod}} \lambda_j \cdot (\rho_j - 1) \cdot s_{j,l,n}) \nonumber\\
\text{subject to}  & \hspace{0.5cm} \eqref{memory-gpu} - \eqref{previous-mode}.
\nonumber
\end{align}}

 {Problem $P_m$ selects the servers with the lowest idle power while accounting for the dynamic power incurred by assigning the workloads to the nodes.
The third term in the objective function is a reward for deploying low-priority workloads ($\rho_j = 0$) and it vanishes for high-priority workloads ($\rho_j = 1$), whose deployment is already enforced by constraint~\eqref{pod-same-location}. Without this term, no low-priority workload would be deployed, since any placement only increases the power consumption. The tunable parameter $\lambda_j \geq 0$, expressed in the same unit as power, sets the reward for deploying workload $j$, and can be chosen by the operator according to the importance of the workload. Specifically, workload $j$ is deployed on an already active node with spare capacity only if $\lambda_j > P^{\mathrm{DYN}}_{j,l,n}$, i.e., if its reward exceeds the dynamic power it incurs; for $\lambda_j \leq \min_{l,n} P^{\mathrm{DYN}}_{j,l,n}$, including $\lambda_j = 0$, it is never deployed. Increasing $\lambda_j$ further raises the priority of workload $j$ relative to power savings: as long as the total net reward $\sum_{j:\rho_j=0} (\lambda_j - \min_{l,n} P^{\mathrm{DYN}}_{j,l,n})$ remains below $\min_{l,n} P^{\mathrm{idle}}_{l,n}$, low-priority workloads never cause an additional node to be activated, whereas larger values allow the optimizer to activate a node when the reward of the workloads it would host outweighs its power cost. 
}  {The general case where resources are limited is handled by setting $\rho_j=0$ for all workloads and assigning the workloads that should be served first a reward $\lambda_j$ much larger than the idle power of any node, so that as many of them as possible are deployed.} Finally, the case where nodes are always active is formulated by setting $\theta_{l,n}=1$ for all nodes and clusters, which allows considering different objectives (e.g., revenue maximization).

Problem $P_m$ is a binary linear program and is NP-hard  {(in fact, strongly NP-hard, see Proposition~\ref{prop:obstruction})}, as restricting it to single-container pods, a uniform sharing mode, and a single resource dimension per node yields exactly the bin packing problem~\cite{garey1979computers}.  
\begin{proposition}
\label{prop:obstruction}
 {(i) For fixed $\mathbf{s}$ and $\theta_{l,n}=1$, deciding whether a feasible $(\mathbf{y},\mathbf{mod})$ exists on a single node is strongly NP-complete; hence $P_m$ is strongly NP-hard and, unless $\mathrm{P}=\mathrm{NP}$, no polynomial-time algorithm achieves a finite approximation ratio for $P_m$. (ii) Even on instances where feasibility is trivial, no polynomial-time algorithm guarantees fewer than $\tfrac{3}{2}\,P_m^*$ active nodes unless $\mathrm{P}=\mathrm{NP}$, where $P_m^*$ is the optimal number of active nodes, as $P_m$ generalizes bin packing~\cite{garey1979computers}.}
\end{proposition}

\begin{proof}[Proof sketch]
See Appendix~\ref{prop1}.
\end{proof}

\begin{remark} \label{remark}
 {The continuous relaxation of the compact formulation of $P_m$ provides a weak lower bound. For instance, with $n$ exclusive-mode pods of demand $\varepsilon R$ on single-partition nodes, any integral solution activates $n$ nodes, whereas distributing each pod uniformly and setting $\theta_{l,n}=\varepsilon$ satisfies every $\theta$-scaled capacity constraint, so that the relaxation admits a solution of value $n\varepsilon$. Rounding-based heuristics built on this relaxation are therefore not expected to perform well.}
\end{remark}
Although commercial solvers such as Gurobi can efficiently solve medium-scale instances optimally, their runtime and memory requirements grow rapidly with larger instances, as we will show in Sec.~\ref{sec:simulation-results}.
To address these challenges, in Section \ref{sec:hybrid_solver}, we introduce a hybrid algorithm with substantially lower computational complexity to be used in large-scale scenarios.
\subsection{Hybrid  Placement Solver}
\label{sec:hybrid_solver}

\begin{algorithm}[t]
\small
\caption{Hybrid Solver for AI-RAN Orchestration}
\label{alg:hybrid}
\KwIn{Nodes $\mathcal{N} = \bigcup_{l \in \pazocal L} \mathcal{N}_l$, pods $\pazocal{N}_{pod}$}
\KwOut{Placement decisions for all pods}
Compute $\mathcal{N}^{\text{com}}_j$ and $w_j =|\mathcal{N}^{\text{com}}_j|/|\mathcal{N}|$  $\forall j \in \pazocal{N}_{pod}$\;
$\mathcal{A} \gets$ nodes with active partitions; $\mathcal{B} \gets \mathcal{N} \setminus \mathcal{A}$\;
 {Rank $\mathcal{A}$ and $\mathcal{B}$ by increasing $P_{l,n}^{\mathrm{DYN\text{-}MAX}}/\kappa_{l,n}$ and $(P_{l,n}^{\mathrm{ON}}+P_{l,n}^{\mathrm{DYN\text{-}MAX}})/\kappa_{l,n}$, respectively}\;
 {$\pazocal{N}^{H} \gets \{j: \rho_j=1\}$; $\pazocal{N}^{L} \gets \{j: \rho_j=0\}$}\;
\SetVlineSkip{0pt}
\For{each node $n$ in ranked $[\mathcal{A}, \mathcal{B}]$}{
    Solve $\mathcal{P}_h(n)$  {over $\pazocal{N}^{H}$} using Gurobi\;
    Remove placed pods from  {$\pazocal{N}^{H}$}\;
    \If{ {$\pazocal{N}^{H}$}$ = \emptyset$}{\textbf{break}\;}
}
\For{ {each ranked active node $n$}}{
     {Solve $\mathcal{P}_h(n)$ over $\{j \in \pazocal{N}^{L}: \lambda_j > P^{\mathrm{DYN}}_{j,l,n}\}$}\;
     {Remove placed pods from $\pazocal{N}^{L}$}\;
}
\end{algorithm}

 {Two principal approaches for solving large-scale mixed-integer programs are relaxation and decomposition~\cite{fisher2004lagrangian,conforti2014integer,boyd2011distributed,rahmaniani2017benders}. Proposition~\ref{prop:obstruction} and Remark~\ref{remark} show that both are ill-suited to $P_m$: relaxations can yield arbitrarily weak bounds, while iterative decomposition faces an NP-hard subproblem at every iteration. Moreover, splitting-based methods often require hundreds or thousands of iterations~\cite{bragin2015convergence} and lack convergence guarantees over binary domains~\cite{boyd2011distributed}. We therefore propose a hybrid solver that decomposes $P_m$ into per-node subproblems via node ranking and solves each of them exactly. This limits the number of NP-hard solves to one per node, so that it scales only with the number of nodes.}
 {To account for the optional workloads ($\sum_{j\in\pazocal N_{pod}} \lambda_j \cdot (\rho_j - 1) \cdot s_{j,l,n}$), the solver runs in two phases. In the first phase, only the high-priority pods ($\rho_j=1$) are considered for deployment. In the second phase, low-priority pods ($\rho_j=0$) are placed only on nodes that are active after the first phase, depending on $\lambda_j$ restricted to pods with $\lambda_j > P^{\mathrm{DYN}}_{j,l,n}$ and weighted by their net reward $\lambda_j - P^{\mathrm{DYN}}_{j,l,n}$, so that, in line with Sec.~\ref{power-minimization-problem}, no additional node is activated for them.}

 {
Alg.~\ref{alg:hybrid} summarizes the proposed approach for both phases, which each consists of two components: node ranking, and per-node placement optimization. We describe each component in detail below.
}

 {\textbf{Node ranking.}
Initially we divide nodes into two ordered sets. The set~$\mathcal{A}\subseteq\pazocal N$ contains nodes with at least one active \gls{mig} partition, and set~$\mathcal{B}=\pazocal N \setminus \mathcal{A}$ contains nodes whose partitions are all idle. Set~$\mathcal{A}$ is processed first, which favors the consolidation of workloads on already active nodes and keeps idle nodes powered down, in line with the energy-minimization objective. We introduce Prop.~\ref{prop:saturation}, which shows that an optimal solution of $P_m$ activates a new node only for workloads that do not fit on the active ones, which promotes higher resource utilization across active nodes while avoiding unnecessary node activation.
\begin{proposition}\label{prop:saturation}
 {Consider $P_m$ with identical servers and $\rho_j = 1$ for all $j \in \mathcal{N}_{pod}$, and $P_{l,n}^{\mathrm{ON}} = P_{l,n}^{\mathrm{idle}}$, for all $l\in\mathcal{L}$, and $n \in \mathcal{N}_l$. In every optimal solution of $P_m$, no node is activated to host workloads that can be accommodated on the other active nodes. That is, if $\theta_{l,n} = 1$, the workloads placed on node $(l,n)$ cannot all be moved to the other active nodes without violating the constraints of $P_m$.}
\end{proposition}
\begin{proof}
See Appendix~\ref{prop2}.
\end{proof}
Motivated by Prop.~\ref{prop:saturation}, we upper-bound the dynamic power of an active node by its value at full load, $P_{l,n}^{\mathrm{DYN\text{-}MAX}}$, i.e., $\sum_{j\in\pazocal N_{pod}} s_{j,l,n} \cdot P_{j,l,n}^{\mathrm{DYN}} \leq \theta_{l,n} \cdot P_{l,n}^{\mathrm{DYN\text{-}MAX}}$. For a node in $\mathcal{A}$, which already hosts workloads from previous batches, $P_{l,n}^{\mathrm{DYN\text{-}MAX}}$ is the dynamic power required to fully load its remaining resources, i.e., it excludes the power drawn by the workloads already running on the node. Hosting new workloads on such a node thus costs at most $P_{l,n}^{\mathrm{DYN\text{-}MAX}}$, whereas activating a node in $\mathcal{B}$ costs $P_{l,n}^{\mathrm{ON}} + P_{l,n}^{\mathrm{DYN\text{-}MAX}}$. Finally, let $\kappa_{l,n}$ denote the number of outstanding pods in $\pazocal N_{pod}$ that fit individually on node $(l,n)$ given its available resources. Since a node cannot host more than $\kappa_{l,n}$ workloads, the ratio $P_{l,n}^{\mathrm{DYN\text{-}MAX}}/\kappa_{l,n}$ for a node in $\mathcal{A}$, and $(P_{l,n}^{\mathrm{ON}}+P_{l,n}^{\mathrm{DYN\text{-}MAX}})/\kappa_{l,n}$ for a node in $\mathcal{B}$, is the lowest power per workload that node $(l,n)$ can achieve. Within each set, nodes are therefore ranked in increasing order of this ratio, so that the nodes that are cheapest relative to the workloads they can absorb are used first. For identical servers, the ranking within $\mathcal{B}$ reduces to decreasing $\kappa_{l,n}$.}

\textbf{Per-node subproblem.}
Motivated by Prop.~\ref{prop:saturation}, the optimal solution of $P_m$ tends to
drive each node toward maximum resource utilization. The solver therefore aims to maximize the number of
workloads placed on each node. However, pods with fewer compatible nodes should
receive higher priority: if they are not placed early, the capacity of their
compatible nodes is likely to be consumed by other pods. We therefore maximize a
weighted number of placed pods at each step, where hard-to-place pods receive larger
weights. To this end, for each pod~$j$, we define the compatibility ratio $ w_j = \frac{|\mathcal{N}^{\text{com}}_j|}
               {\left|\bigcup_{l \in \pazocal{L}} \mathcal{N}_l\right|}$,
where $\mathcal{N}^{\text{com}}_j \subseteq \bigcup_{l \in \pazocal{L}} \mathcal{N}_l$
is the set of nodes on which pod~$j$ can be deployed. Each placed pod is then weighted
by $10^{(1 - w_j)}$, so that pods with fewer compatible nodes contribute more to the
objective.\footnote{We adopt the exponential weighting $10^{(1 - w_j)}$, which
outperformed linear and rank-based weighting in our experiments.}
 {Accordingly, the per-node subproblem~$\mathcal{P}_h(n)$ maximizes
$\sum_{j} s_j \cdot 10^{(1 - w_j)}$, where $s_j \in \{0,1\}$ indicates whether pod~$j$
is placed on node~$n$, subject to the constraints of $P_m$ restricted to node~$n$.
Since only a single node is considered, the node and cluster indices are dropped, and
the constraints reduce to the partition-, \gls{gpu}-, and node-level resource and
compatibility constraints. The full formulation is omitted for brevity.} 

 {In phase two, optional workloads are deployed only on active nodes. For optional workloads with $\lambda_j \neq 0$, nodes are ranked as in phase one; the difference lies in the per-node deployment, where workloads are weighted directly by $\lambda_j - P^{\mathrm{DYN}}_{j,l,n}$, as it already reflects their importance.}

 {A standard way to assess a  hybrid heuristic is to derive a worst-case
approximation guarantee. For Problem $P_m$, however, no such guarantee
exists in general: by Prop.~\ref{prop:obstruction}(i), no
polynomial-time algorithm achieves a finite approximation ratio unless
$\mathrm{P}=\mathrm{NP}$, and by (ii) a ratio below $3/2$ is ruled out
even when feasibility is trivial. We therefore evaluate the proposed
heuristic empirically, through simulations and a prototype implementation.}

\section{Prototype and Performance Evaluation} \label{sec:simulation-results}

\subsection{Validating and Comparing \texorpdfstring{\texttt{\mig-CI}}{MIG-CI}}
\label{sec:exp-ci}

In this section, we experimentally evaluate and compare \texttt{\mig-CI} (Sec.~\ref{sec:infra}) against commercially available GPU sharing solutions for AI-RAN, focusing on understanding whether \gls{ran} performance can be protected while also optimizing the performance of AI workloads. All experiments are conducted on an NVIDIA Grace Hopper GH200 server with Red Hat OpenShift 4.18 (Kubernetes 1.31). 
We consider a single \mig GI partition (i.e., \emph{7g}, using the full GPU) managed by our extended DRA plugin (Sec.~\ref{sec:mig-ci}) and shared by two workloads. The 5G RAN workload is the NVIDIA Aerial cuPHY controller stack serving 16 UEs, each generating 100\,Mbps of downlink traffic via Keysight RuSIM, for an aggregate load of $\approx$1.6\,Gbps. The cuPHY controller is scheduled onto its own \emph{3g} CI (i.e., 48 GiB of memory, 3/7 of the total SMs). The AI inference workload uses vLLM~\cite{kwon2023efficient} configured to serve \texttt{Meta-Llama-3.3-70B-Instruct-AWQ-INT4}~\cite{grattafiori2024llama3herd}.
vLLM is scheduled onto a separate \emph{4g} CI (48 GiB of memory, 4/7 of the total SMs) within the same GI via the DRA plugin. 

We evaluate three configurations. A classic \mig configuration where each workload receives a dedicated GI with its own memory slice, limiting the context to 8192 tokens due to restricted KV cache capacity. We also consider two configurations for the proposed \texttt{\mig-CI} where cuPHY and vLLM occupy separate CIs within the same GI and share the full GPU memory, with a context of 8192 and 32768 tokens, respectively. 
Note that limiting the context size of the LLM in the classic MIG configuration is necessary due  {to} limited resource availability. Indeed, vLLM reported 5.73\,GiB of available KV cache memory, which is sufficient for approximately 18,768 tokens (a maximum concurrency of $2.29\times$ at the 8192-token context length). On the contrary, under the two \texttt{\mig-CI} configurations, the same engine had access to 35.9\,GiB of KV cache, dramatically increasing concurrent sequences. 

Benchmarking is performed using GuideLLM~\cite{guidellm2024}, an open-source tool for programmatically benchmarking LLM inference performance.
Our benchmark consists of a baseline single-request latency measurement (50 requests in synchronous mode), a throughput sweep (rate-10 sweep profile, 60~s), and concurrent-request tests at concurrency levels $u \in (1, 2, 4, 8, 16, 64)$ (each 60~s with saturation detection enabled). The cuPHY controller runs continuously under full UE load throughput, and the downlink throughput reported by cuPHY is logged every second. 

\begin{figure}[t!]
  \centering
  \includegraphics[width=.92\linewidth]{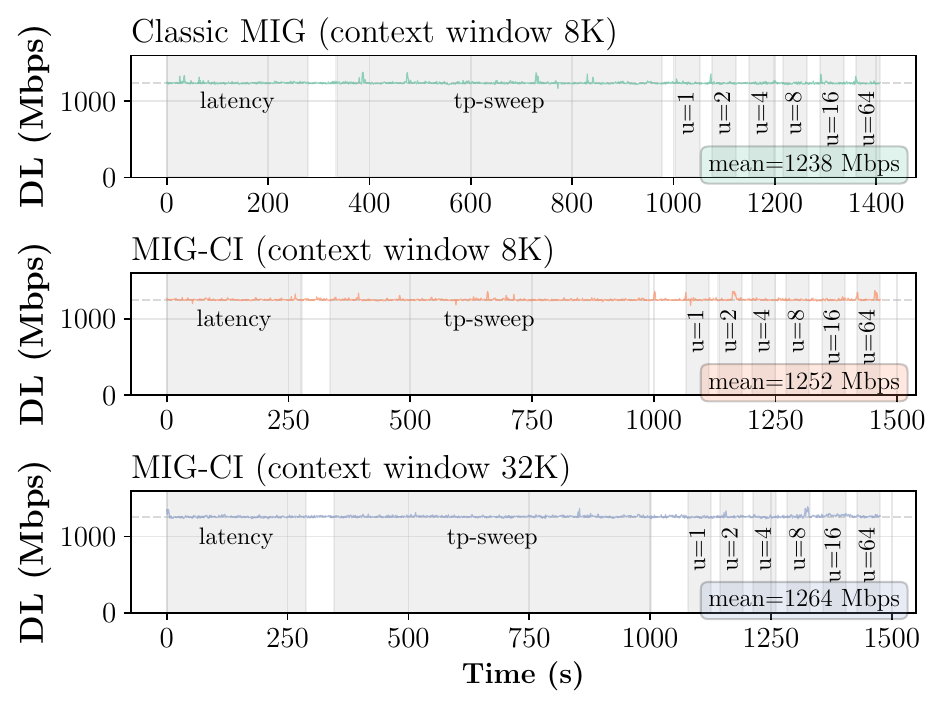}
  \caption{cuPHY DL throughput over time for each configuration during the full benchmark suite. Shaded regions indicate individual GuideLLM test phases.}
  \label{fig:tp_timeseries}
\end{figure}

 \subsubsection{Profiling Results}


Figure~\ref{fig:tp_timeseries} compares throughput between the different sharing modes for increasing number of concurrent users submitting requests to the LLM. Results confirm that workload isolation via vanilla \mig or \texttt{\mig-CI} enables safe AI-RAN coexistence. The downlink throughput is stable and comparable across the three regulated configurations, with slightly different average values of 1238, 1252, and 1264\,Mbps, respectively. Results confirm that sharing CIs in AI-RAN via \texttt{\mig-CI} is safe and effective.

\begin{figure}[t!]
\centering
\begin{subfigure}[t]{0.48\columnwidth}
\centering
\includegraphics[width=\linewidth]{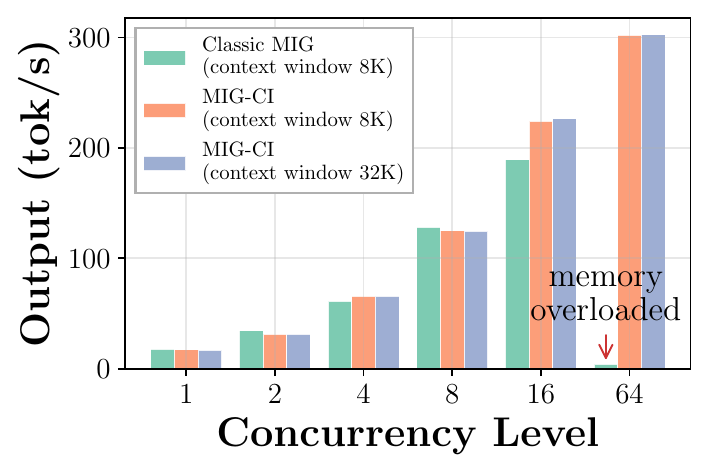}
\vspace{-.6cm}
\caption{Output throughput.}
\label{fig:conc_tok}
\end{subfigure}\hfill
\begin{subfigure}[t]{0.48\columnwidth}
\centering
\includegraphics[width=\linewidth]{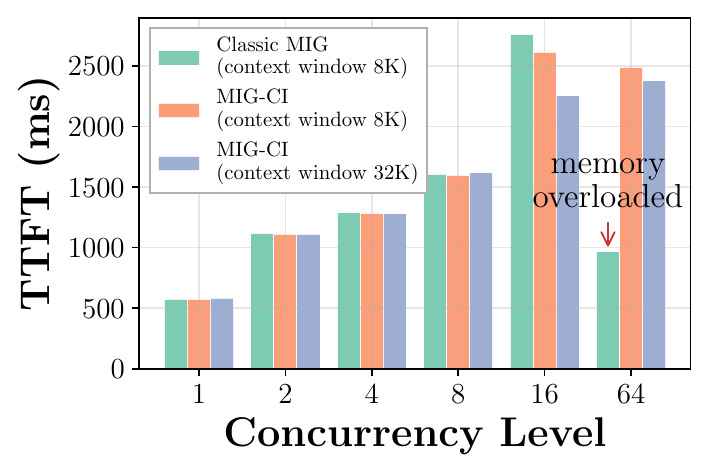}
\vspace{-.6cm}
\caption{TTFT p99.}
\label{fig:ttft_p99}
\end{subfigure}
\begin{subfigure}[t]{0.48\columnwidth}
\vspace{.2em}
\centering
\includegraphics[width=\linewidth]{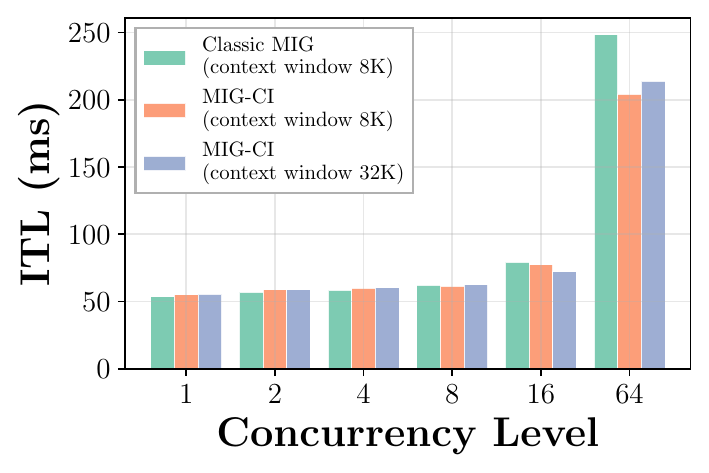}
\vspace{-.6cm}
\caption{Inter-token latency p99.}
\label{fig:itl_p99}
\end{subfigure}\hfill
\begin{subfigure}[t]{0.48\columnwidth}
\vspace{.2em}
\centering
\includegraphics[width=\linewidth]{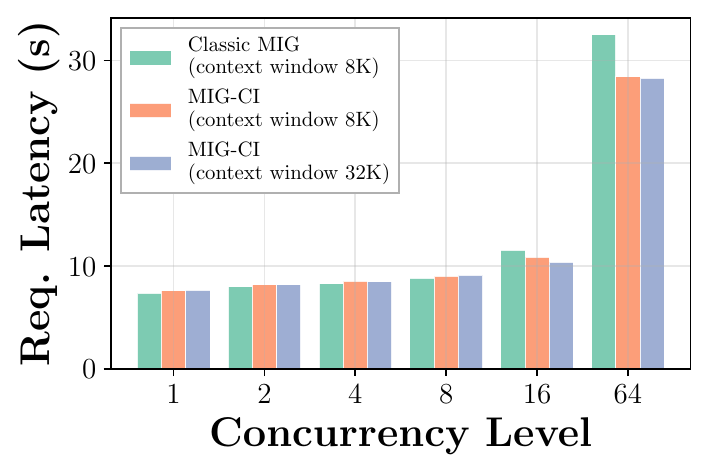}
\vspace{-.6cm}
\caption{Request latency p99.}
\label{fig:latency_p99}
\end{subfigure}
\vspace{5pt}
\caption{LLM inference performance across concurrency levels. (a) Tokens per second. (b)--(d) p99 tail latencies.}
\label{fig:llm_performance}
\end{figure}

Figure~\ref{fig:conc_tok} shows that, at every concurrency level, \texttt{\mig-CI} outperforms classic MIG in tokens per second, especially at higher concurrency levels. Indeed, both \texttt{\mig-CI} configurations benefit from accessing the parent GI shared memory as vLLM can allocate a substantially larger KV cache (35.9 GiB vs. 5.7 GiB in the classic \mig case) and support more concurrent sequences. The improvements from using \texttt{\mig-CI} are even more substantial at concurrency $u=64$, where the classic MIG configuration is severely memory-bottlenecked by its 5.7 GiB KV cache that cannot sustain 64 concurrent sequences, causing vLLM to reject or queue requests and collapsing throughput to approximately 4 tok/s, while both \texttt{\mig-CI} configurations sustain around 302 tok/s.
Figures~\ref{fig:ttft_p99},~\ref{fig:itl_p99}, and~\ref{fig:latency_p99} show the p99 tail latencies for time-to-first-token (TTFT), inter-token latency (ITL), and end-to-end request latency across concurrency levels. At concurrency 64, the \texttt{\mig-CI} configurations reach a TTFT of approximately 2.4~s, an ITL of around 210~ms, and a request latency of approximately 28.4~s. In general, latency grows with concurrency as expected, but remains within operationally acceptable bounds. We notice that \texttt{\mig-CI} does not exhibit latency penalties relative to classic MIG, confirming that sharing memory within the GI does not affect inference performance. It is worth pointing out that the classic MIG configuration shows a lower TTFT of 965 ms at concurrency 64. 
This is not because of improved performance
but because most requests are rejected or never scheduled due to the memory bottleneck rather than genuine low-latency response.
 {In contrast to Figure~\ref{fig:crash_comparison}, where both the \gls{sm} and memory are shared, resulting in RAN crashes, this experiment demonstrates how using \gls{ci} as a dedicated resource with an isolated \gls{sm} can improve resource utilization efficiency while enhancing workload performance and \gls{sla} compliance.}
\subsection{Energy-aware Orchestration Evaluation}

\begin{figure}[t]
    \centering
    \includegraphics[width=\linewidth]{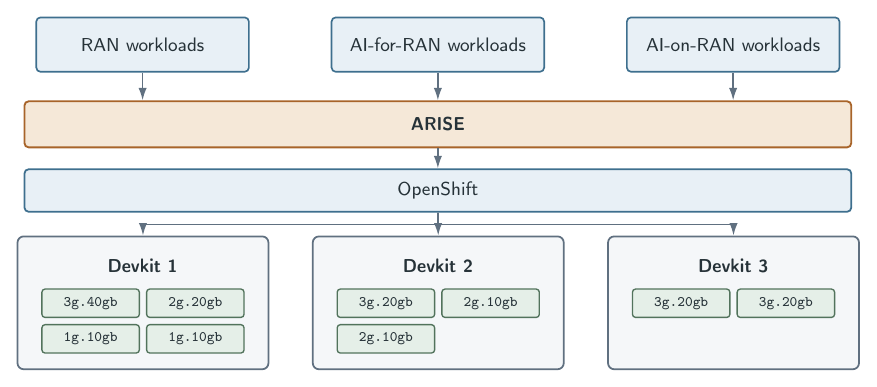}
    \caption{\name's experimental setup.}
    \label{fig:prototype}
\end{figure}

In this section, we evaluate the proposed energy-minimizing resource allocation solution through two complementary methodologies: a testbed prototype and large-scale simulations. For the former, we deploy \name on a cluster of three NVIDIA Aerial DevKit nodes, shown in Figure~\ref{fig:prototype}. The nodes are identical in configuration, differing only in their GPUs: one is equipped with one NVIDIA A100 PCIe 80~GB GPU, the other two with NVIDIA A100 PCIe 40~GB GPUs. 
For the latter, we assess the scalability of the optimization algorithm through simulations spanning a diverse set of infrastructure and workload scenarios.

\subsubsection{Testbed Prototype Evaluation} \label{workload-profi}

To capture the diversity of AI-RAN workloads in our prototype, we consider RAN and AI workloads. 
 {To compare \name with existing resource allocation, we use the closest general-purpose baseline: the Kubernetes scheduler configured for bin packing with the \texttt{MostAllocated} strategy, which scores nodes by the utilization of their resources and favors those with a higher allocation. We consider the five workloads of Table~\ref{tab:k8s_requests}, to be deployed on three devkits.}

\begin{table}[t]
\centering
\footnotesize
\caption{Workloads and their \gls{gpu} requests. The four \ai workloads are language-model training jobs.}
\label{tab:k8s_requests}
\begin{tabular}{lcc}
\toprule
\textbf{Workload} & \textbf{\gls{gpu} memory} & \textbf{Sharing strategy} \\
\midrule
\ran (\gls{oai}) & 19\,GiB & Exclusive \\
DistilGPT2 (82M) & 9\,GiB & Exclusive \\
ALBERT-base (12M) & 9\,GiB & Time-slicing \\
BERT-tiny (4M) & 9\,GiB & Time-slicing \\
GPT-2 (117M) & 9\,GiB & MPS \\
\bottomrule
\end{tabular}
\end{table}
 {Table~\ref{tab:arise_placement} shows the placement computed by \name, and Table~\ref{tab:k8s_placement} the one produced by the \texttt{MostAllocated} Kubernetes scheduler. \name deploys all five workloads on a single node, because it lets the two time-slicing workloads share the 2g.20gb partition. The \texttt{MostAllocated} Kubernetes scheduler needs two nodes.}  {The difference has three causes. First, the \texttt{MostAllocated} Kubernetes scheduler places the workloads one at a time and has no knowledge of those still to come, so each placement is decided in isolation. Second, with \gls{dra}, pods share a \gls{mig} partition by referencing the same ResourceClaim, which has to exist before they are scheduled. The sharing must therefore be known in advance by whoever deploys the workloads. As the two time-slicing workloads are submitted independently, each of them receives its own partition, so the five workloads need five partitions while a node offers four, and a second node becomes necessary whatever the order of arrival. \name requires no such prior knowledge: the optimizer decides which workloads share a partition, and the orchestration pipeline generates the corresponding deployment files. Third, when a workload is not bound to a \gls{mig} profile, its claim selects devices by capacity, e.g., a \gls{gpu} memory of at least 9\,GiB. The \gls{dra} allocator then takes the first device that satisfies the selector rather than the smallest one, so a small workload may occupy a large partition that a more demanding workload needs. \name avoids this, since the partition of every workload is chosen jointly.
}

\begin{table}[t]
\centering
\footnotesize
\caption{Placement computed by \name (one active node).}
\label{tab:arise_placement}
\begin{tabular}{lccc}
\toprule
\textbf{Workload} & \textbf{Node} & \textbf{\gls{mig} partition} & \textbf{Mode} \\
\midrule
\ran (\gls{oai}) & devkit~1 & 3g.40gb & Exclusive \\
DistilGPT2 & devkit~1 & 1g.10gb & Exclusive \\
ALBERT-base & devkit~1 & 2g.20gb (shared) & Time-slicing \\
BERT-tiny & devkit~1 & 2g.20gb (shared) & Time-slicing \\
GPT-2 & devkit~1 & 1g.10gb & MPS \\
\bottomrule
\end{tabular}
\end{table}
\begin{table}[t]
\centering
\footnotesize
\caption{Placement of the Kubernetes scheduler with \texttt{MostAllocated} (two active nodes).}
\label{tab:k8s_placement}
\begin{tabular}{lccc}
\toprule
\textbf{Workload} & \textbf{Node} & \textbf{\gls{mig} partition} & \textbf{Mode} \\
\midrule
\ran (\gls{oai}) & devkit~2 & 3g.20gb & Exclusive \\
DistilGPT2 & devkit~1 & 1g.10gb & Exclusive \\
ALBERT-base & devkit~1 & 2g.20gb & Time-slicing \\
BERT-tiny & devkit~2 & 2g.10gb & Time-slicing \\
GPT-2 & devkit~1 & 1g.10gb & MPS \\
\bottomrule
\end{tabular}
\end{table}

\begin{figure}[t]
    \centering
    \begin{subfigure}[t]{0.48\columnwidth}
        \centering
        \includegraphics[width=\linewidth,height=3.3cm,keepaspectratio]{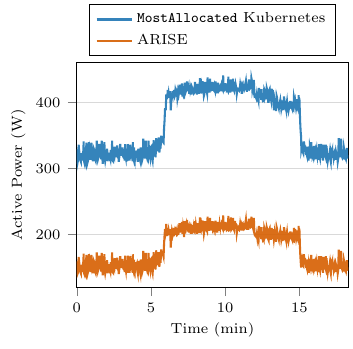}
        \caption{Power over time (Scenario~1).}
        \label{fig:all-scenaios}
    \end{subfigure}
    \hfill
    \begin{subfigure}[t]{0.48\columnwidth}
        \centering
        \includegraphics[width=\linewidth,height=3.3cm,keepaspectratio]{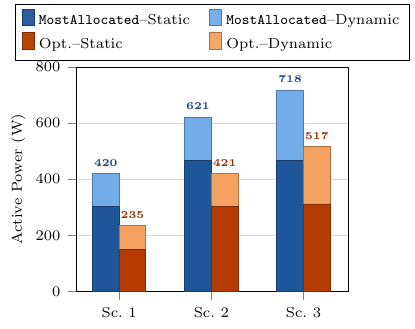}
        \caption{Average power consumption.}
        \label{fig:mutlinode}
    \end{subfigure}
    \caption{Power consumption of \name and the baseline ( {Kubernetes \texttt{MostAllocated} strategy scheduler}) for different scenarios.}
    \label{fig:power-optimal-not-optimal}
\end{figure}

Although the testbed used for our prototype is limited in terms of GPU resources, we perform a set of experiments to quantify power savings attainable in real-world small-scale deployments. We consider three experimental scenarios and compare \name against  {the \texttt{MostAllocated} Kubernetes scheduler of OpenShift}. In Scenario 1 we consider  a single \ran workload and 2 AI training workloads. In Scenarios 2-3, we increase the amount of workloads from 3 to 5 and 8 respectively. The results, shown in Fig.~\ref{fig:all-scenaios}, indicate that the optimizer allocates all resources to a single node, whereas the \texttt{MostAllocated} Kubernetes  {scheduler} distributes the workload across two nodes. As a result, the static power consumption increases from approximately $150\,\mathrm{W}$ to $300\,\mathrm{W}$ due to both nodes remaining active.
Figure~\ref{fig:mutlinode} presents the static and dynamic power consumption for all scenarios. 
The proposed optimization approach reduces energy usage even in this small-scale AI-RAN scenario.  {Fig.~\ref{fig:mutlinode} shows that \name reduces power consumption by approximately $44\%$ in Scenario~1 (from 420~W to 235~W), $32\%$ in Scenario~2 (from 621~W to 421~W), and $28\%$ in Scenario~3 (from 718~W to 517~W),} with savings primarily driven by the elimination of static power from idle nodes.

\subsubsection{Scalability Evaluation via Simulation} \label{scalibility}

To evaluate the scalability of \name across diverse AI-RAN deployment scenarios, we generate synthetic infrastructure and workload instances spanning a wide range of scales and configurations. We consider three different real-world deployment configurations: (i) \textit{dense urban}, with high user density and resource provisioning; (ii) \textit{urban}, with moderate population density and resources; and (iii) \textit{rural}, characterized by low population density and limited infrastructure resources.
Table~\ref{tab:sim-params} summarizes resource profiles and parameters used in our analysis.

\begin{table}[t]
\centering
\footnotesize
\caption{Simulation parameters.}
\label{tab:sim-params}
\resizebox{\columnwidth}{!}{%
\begin{tabular}{@{}l@{\hspace{4pt}}l@{}}
\toprule
Infrastructure   & \begin{tabular}{@{}l@{\hspace{8pt}}c@{\hspace{6pt}}c@{\hspace{6pt}}c@{}}
                     & Dense Urban & Urban & Rural \\
                     Clusters      & 8--12  & 4--6  & 2--3 \\
                     Nodes/cluster & 6--10  & 4--6  & 2--4 \\
                   \end{tabular} \\
\midrule
Node    & 64--128 CPU cores, 256--512~GB memory \\
\midrule
MIG profiles     & \begin{tabular}{@{}l@{\hspace{8pt}}c@{\hspace{6pt}}c@{\hspace{6pt}}c@{\hspace{6pt}}c@{\hspace{6pt}}c@{}}
                     Profile & 1g.10gb & 2g.20gb & 3g.40gb & 4g.40gb & 7g.80gb \\
                     SMs     & 14      & 28      & 42      & 56      & 98 \\
                     Memory  & 10~GB   & 20~GB   & 40~GB   & 40~GB   & 80~GB \\
                   \end{tabular} \\
\bottomrule
\end{tabular}%
}
\end{table}

\begin{figure}[b]
  \centering
  \includegraphics[width=0.62\linewidth]{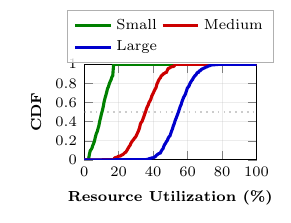}
  \caption{Workload size by resource demand.}
  \label{fig:cdf-distribution}
\end{figure}

\begin{table}[t]
\centering
\footnotesize
\caption{Workload resource requirement profiles.}
\label{tab:workload-requirements}
\setlength{\tabcolsep}{2.5pt}
\renewcommand{\arraystretch}{0.95}
\resizebox{\columnwidth}{!}{%
\begin{tabular}{lcccccc}
\toprule
\textbf{Resource} 
& \textbf{DU} 
& \textbf{CU-CP} 
& \textbf{CU-UP} 
& \textbf{Crit. Inf.} 
& \textbf{Batch Inf.} 
& \textbf{AI Train.} \\
\midrule
GPU SMs (\%)   & 4--20     & 5--15   & 15--40  & 20--50  & 30--70  & 60--100 \\
GPU Memory (GB)  &  3--16  & 1--4    & 4--12   & 4--16   & 8--24   & 16--40 \\
CPU Cores      &    3--16 & 2--8    & 8--24   & 4--12   & 8--16   & 16--32 \\
System Memory (GB)  & 12-62 & 4--16   & 16--48  & 8--24   & 16--48  & 64--128 \\
Scheduling        & EXC  & EXC  & EXC  & MPS/TS & Flexible & MPS/TS \\
\bottomrule
\end{tabular}%
}
\end{table}
\begin{table}[t]
\centering
\footnotesize
\caption{Workload distribution by region type.}
\label{workloads-distribution-table}
\begin{tabular}{lccc}
\toprule
\textbf{Workload} & \textbf{Dense Urban} & \textbf{Urban} & \textbf{Rural} \\
\midrule
DU        & 25\% & 30\% & 40\% \\
CU-CP     & 10\% & 15\% & 20\% \\
CU-UP     & 15\% & 15\% & 15\% \\
Crit. Inf.  & 25\% & 20\% & 15\% \\
Batch Inf.  & 15\% & 10\% & 5\%  \\
AI Train.  & 10\% & 10\% & 5\%  \\
\bottomrule
\end{tabular}
\end{table}

\begin{figure*}[t!]
\centering
\begin{subfigure}[b]{0.32\textwidth}
    \centering
    \includegraphics[width=\linewidth]{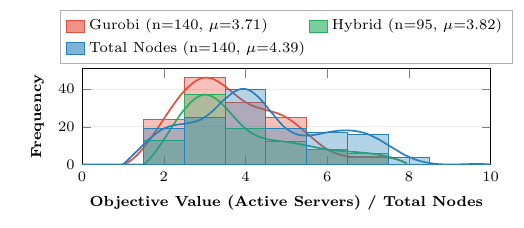}
    \vspace{-.45cm}
    \caption{Rural (Large)}
    \label{fig:rural_large}
\end{subfigure}
\hfill
\begin{subfigure}[b]{0.32\textwidth}
    \centering
    \includegraphics[width=\linewidth]{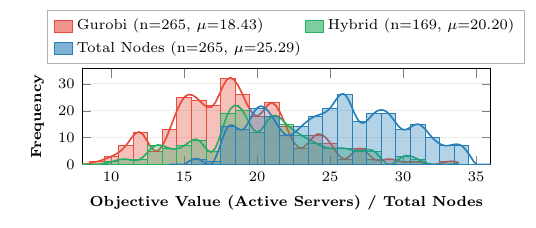}
    \vspace{-.45cm}
    \caption{Urban (Large)}
    \label{fig:urban_large}
\end{subfigure}
\hfill
\begin{subfigure}[b]{0.32\textwidth}
    \centering
    \includegraphics[width=\linewidth]{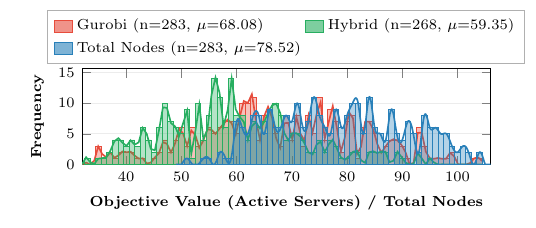}
    \vspace{-.45cm}
    \caption{Dense Urban (Large)}
    \label{fig:dense_urban_large}
\end{subfigure}

\vspace{0.5em}

\begin{subfigure}[b]{0.32\textwidth}
    \centering
    \includegraphics[width=\linewidth]{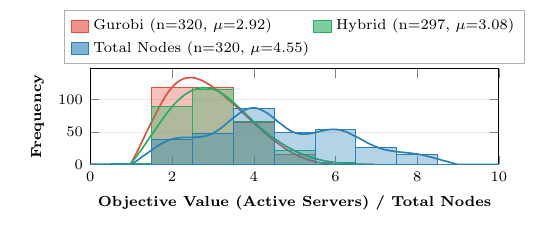}
    \vspace{-.45cm}
    \caption{Rural (Medium)}
    \label{fig:rural_medium}
\end{subfigure}
\hfill
\begin{subfigure}[b]{0.32\textwidth}
    \centering
    \includegraphics[width=\linewidth]{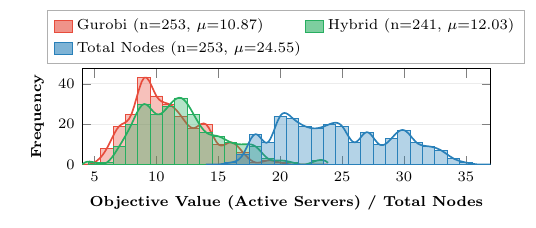}
    \vspace{-.45cm}
    \caption{Urban (Medium)}
    \label{fig:urban_medium}
\end{subfigure}
\hfill
\begin{subfigure}[b]{0.32\textwidth}
    \centering
    \includegraphics[width=\linewidth]{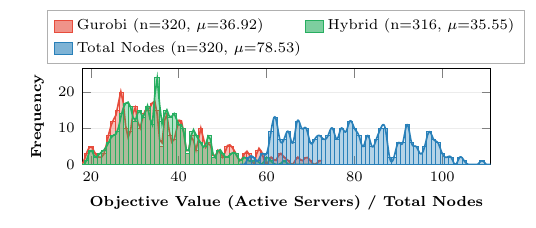}
    \vspace{-.45cm}
    \caption{Dense Urban (Medium)}
    \label{fig:dense_urban_medium}
\end{subfigure}

\vspace{0.5em}

\begin{subfigure}[b]{0.32\textwidth}
    \centering
    \includegraphics[width=\linewidth]{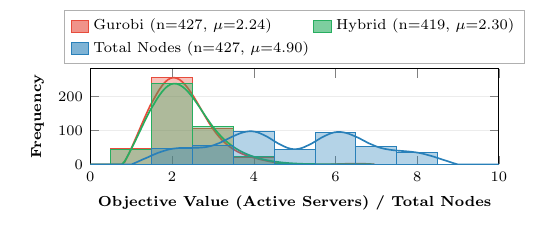}
    \vspace{-.45cm}
    \caption{Rural (Small)}
    \label{fig:rural_small}
\end{subfigure}
\hfill
\begin{subfigure}[b]{0.32\textwidth}
    \centering
    \includegraphics[width=\linewidth]{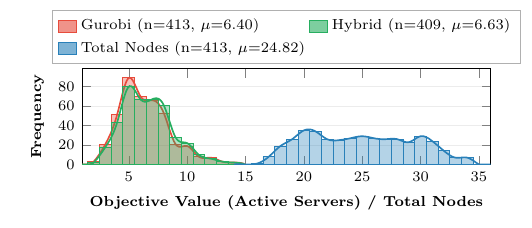}
    \vspace{-.45cm}
    \caption{Urban (Small)}
    \label{fig:urban_small}
\end{subfigure}
\hfill
\begin{subfigure}[b]{0.32\textwidth}
    \centering
    \includegraphics[width=\linewidth]{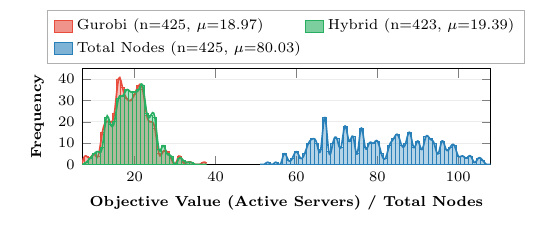}
    \vspace{-.45cm}
    \caption{Dense Urban (Small)}
    \label{fig:dense_urban_small}
\end{subfigure}

\caption{Number of active servers for different solvers, deployment scenarios, and problem sizes.}
\label{fig:solver_comparison_all}
\end{figure*}

\begin{figure}[t!]
    \centering
    \tikzexternaldisable
    \begin{tikzpicture}
        \node[anchor=south west, inner sep=0] (img)
            {\includegraphics[width=0.95\linewidth]{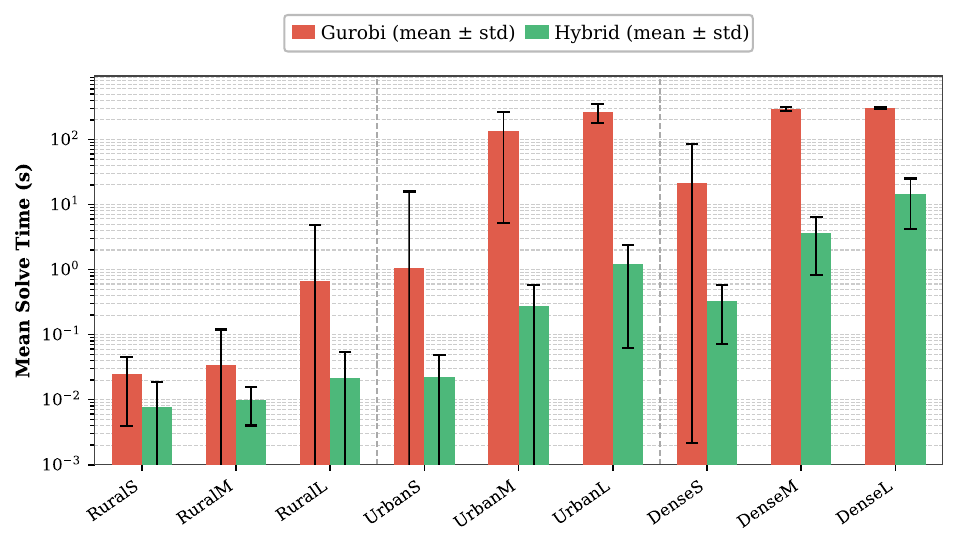}};
        \begin{scope}[x={(img.south east)}, y={(img.north west)}]
            \node[fill=white, inner sep=1pt, anchor=west, font=\tiny]
                at (0.57, 0.935) {Hybrid (mean $\pm$ std)};
        \end{scope}
        \begin{scope}[x={(img.south east)}, y={(img.north west)}]
            \node[fill=white, inner sep=1pt, anchor=west, font=\tiny]
                at (0.33, 0.935) {Gurobi (mean $\pm$ std)};
        \end{scope}
    \end{tikzpicture}
    \tikzexternalenable
    \caption{Time to compute a solution.}
    \label{fig:solve_time_comparison_all}
\end{figure}
\begin{figure*}[t!]
    \centering
    \begin{subfigure}[b]{0.32\textwidth}
        \centering
        \includegraphics[width=\linewidth]{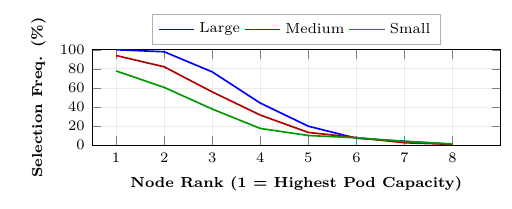}
        \vspace{-.45cm}
        \caption{Rural}
        \label{fig:ranking_rural}
    \end{subfigure}
    \hfill
    \begin{subfigure}[b]{0.32\textwidth}
        \centering
        \includegraphics[width=\linewidth]{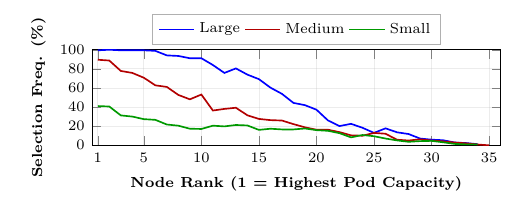}
        \vspace{-.45cm}
        \caption{Urban}
        \label{fig:ranking_urban}
    \end{subfigure}
    \hfill
    \begin{subfigure}[b]{0.32\textwidth}
        \centering
        \includegraphics[width=\linewidth]{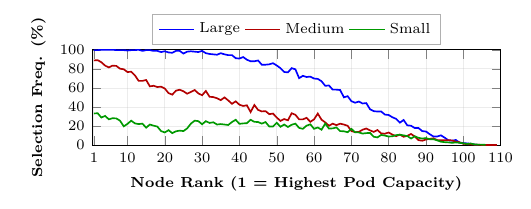}
        \vspace{-.45cm}
        \caption{Dense Urban}
        \label{fig:ranking_dense_urban}
    \end{subfigure}
    \caption{Node rank selection frequency of the Gurobi optimal solution across all feasible Monte Carlo runs.}
    \label{fig:ranking_comparison_all}
\end{figure*}

 Workload resource requirement profiles and their distribution within each scenario are summarized in Tables \ref{tab:workload-requirements} and \ref{workloads-distribution-table}. 
We also differentiate workloads and categorize them into three size classes, i.e., small, medium, and large. 
For each region type and utilization category we run 500 Monte Carlo simulations with randomly generated workload demands.  {We set $\lambda_j = 0$ in all Monte Carlo runs, as this study focuses on the prioritized deployment of mandatory (guaranteed \ran) workloads in AI-RAN networks. }
Figure~\ref{fig:cdf-distribution} shows the \gls{cdf} describing the distribution of resource demand across all simulations. The same workload distribution is used for all experiments and across all resource types. 

 {Fig.~\ref{fig:solver_comparison_all} compares the number of active nodes required to serve all workloads under Gurobi and the proposed hybrid solver. As a baseline, we also report the distribution of the total number of nodes in each instance (blue), which corresponds to the common practice of keeping all servers powered on regardless of the load. For both algorithms, we set a maximum computing time of 300~s, after which we use the best solution found so far as a placement decision that takes minutes can lead to service interruption.
In the figure, $n$ denotes the number of instances in which the solver accommodates all workloads, and $\mu$ the mean number of active servers across those instances. Note that we do not apply a feasibility test when generating the 500 Monte Carlo instances, so some of them admit no placement that serves all workloads, e.g., due to insufficient resources or to a workload requesting a \gls{mig} partition larger than any available one. In these cases, \name falls back to a partial deployment: the hybrid algorithm proceeds node by node and accommodates as many workloads as possible. Part of these cases can be filtered out in the pre-assessment phase, by checking that at least one compatible \gls{mig} partition exists for each workload.
The gap between the active-server and total-node distributions shows the savings over the always-on baseline, and depends primarily on the load. Under light load (Figs.~\ref{fig:solver_comparison_all}g--\ref{fig:solver_comparison_all}i), the two distributions are clearly separated, and \name keeps only about a quarter of the servers active in the urban and dense urban scenarios, i.e., a reduction of about $75\%$. Under medium load (Figs.~\ref{fig:solver_comparison_all}d--\ref{fig:solver_comparison_all}f), the reduction is about $50\%$, while under heavy load (Figs.~\ref{fig:solver_comparison_all}a--\ref{fig:solver_comparison_all}c) the distributions overlap and the reduction drops to $13$--$27\%$, as most of the capacity is needed to serve the workloads. The rural scenario follows the same trend with smaller reductions ($54\%$, $36\%$, and $15\%$), since with only a few nodes per instance each active node accounts for a large share of the infrastructure. Regarding the two solvers, across the seven scenarios in which Gurobi reaches optimality, the  hybrid solution incurs an average optimality gap of approximately $5.3\%$, with a worst case of $10.67\%$ in the urban medium scenario. The  hybrid solver finds a complete placement in fewer instances than Gurobi, with the largest difference under heavy load in the rural and urban scenarios (Figs.~\ref{fig:solver_comparison_all}a--\ref{fig:solver_comparison_all}b). In the two largest scenarios (dense urban large and medium, Figs.~\ref{fig:solver_comparison_all}c and~\ref{fig:solver_comparison_all}f), Gurobi fails to reach optimality within the 300~s limit (see below), whereas the  hybrid solution uses $12.8\%$ and $3.7\%$ \emph{fewer} active servers, respectively. This indicates that the  hybrid solver becomes the preferred option as the problem size grows.}
 {In infeasible cases, where no feasible solution exists for optimization problem $P_m$, either because the problem is inherently infeasible, the solver converges to a suboptimal solution that does not satisfy all constraints, or Gurobi fails to identify a feasible solution within the predefined time limit, the resulting placement may not accommodate all mandatory workloads. In such cases, the hybrid approach can be employed to perform node-by-node workload placement, thereby deploying as many workloads as possible while respecting the available resources. Any high-priority workloads that cannot be allocated are either deferred to the next workload batch or, if immediate deployment is required, handled according to the predefined workload-specific policies. Depending on the current workload state and deployment requirements, these policies may trigger workload relocation to other available nodes. Since the appropriate handling strategy depends on the operational requirements and current state of the workloads, we leave this decision to the corresponding workload-specific policies.}

Regarding runtime, Fig.~\ref{fig:solve_time_comparison_all} shows that the  hybrid solution reduces solve time considerably. In the most dense scenario, solve time drops from over 300~s (Gurobi) to approximately 14~s. Finally, we validate the node-ranking strategy employed by our  hybrid algorithm in Sec.~\ref{sec:hybrid_solver}, which ranks inactive nodes in ascending order of the ratio $(P_{l,n}^{\mathrm{ON}}+P_{l,n}^{\mathrm{DYN\text{-}MAX}})/\kappa_{l,n}$. Fig.~\ref{fig:ranking_comparison_all} illustrates the selection frequency of nodes across different ranks. Rank-1 nodes (i.e., those with the lowest ratio) exhibit the highest selection frequency in Gurobi's solutions, demonstrating that nodes with lower ratios are more likely to be selected. This observation is consistent with the ordering adopted by the  hybrid solver.

\section{Conclusion}
In this paper, we explored approaches for sharing infrastructure resources, particularly \gpu resources, which are critical for effective AI-RAN coexistence. We presented the \name orchestrator and infrastructure, for managing \ai-\ran workloads on shared infrastructure, based on a novel mechanism for GPU sharing on cloud RAN environments. \name includes resource assessment and, most importantly, optimization algorithms to allocate resources according to the operator’s intent; in this work, we focus on minimizing energy consumption by reducing the number of active nodes hosting workloads. 
We also proposed a hybrid method that achieves near-optimal performance with significantly reduced computational complexity. We evaluated the proposed algorithms through a practical prototype deployed in a testbed and complement these experiments with simulation results to further validate the approach.

\appendices
\section{Proof of Proposition \ref{prop:obstruction}} \label{prop1}
(i)~Given a \textsc{3-Partition} instance $a_1,\dots,a_{3m}$ with
$\sum_i a_i = mB$ and $B/4<a_i<B/2$, build an instance of $P_m$ with one
node hosting $m$ MIG partitions in TS mode, each with
$R^{\mathrm{MIG\text{-}MEM}}=B$, non-binding CPU, memory and SM capacities,
and $3m$ mandatory single-container pods requesting TS mode with
$r^{\mathrm{MIG\text{-}MEM}}=a_i$. By constraint \eqref{memory-gpu} and
$\sum_i a_i=mB$, a feasible placement fills every partition exactly, which
by the bounds on $a_i$ is a partition into $m$ triples of sum $B$, and
conversely. Any algorithm with a finite approximation ratio returns a
feasible solution whenever one exists, and would thus decide
\textsc{3-Partition}, which is strongly NP-complete.
 {(ii)~Take a \textsc{Partition} instance with $\sum_i a_i=2B$, single-container pods requesting TS mode with $r^{\mathrm{MIG\text{-}MEM}}=a_i$, identical single-partition nodes of capacity $B$ in sufficient number for a feasible placement to always exist, and $P^{\mathrm{DYN}}_{j,l,n}=0$. The optimum activates two nodes if a perfect partition exists and at least three otherwise, so a ratio below $3/2$ would decide \textsc{Partition}.}

\section{Proof of Proposition \ref{prop:saturation}} \label{prop2}
With identical servers, $P^{\mathrm{idle}}_{l,n} = P^{\mathrm{idle}} > 0$ for all nodes, and the dynamic power of workload $j$ depends only on the resources it requests, i.e., $P^{\mathrm{DYN}}_{j,l,n} = P^{\mathrm{DYN}}_{j}$. Since $\rho_j = 1$, constraint~\eqref{pod-same-location} places every workload exactly once, so the total dynamic power $\sum_{j\in\mathcal{N}_{pod}} P^{\mathrm{DYN}}_{j}$ is the same for every feasible placement, and the objective of $P_m$ equals $P^{\mathrm{idle}} \sum_{l\in\mathcal{L}} \sum_{n\in\mathcal{N}_l} \theta_{l,n}$ plus a constant. Assume, by contradiction, that in an optimal solution the workloads placed on an active node $(l,n)$ can all be moved to the other active nodes. These nodes are already active, so moving the workloads adds no idle power. Node $(l,n)$ then hosts no workload and, as $\theta_{l,n}$ only scales the right-hand sides of the capacity constraints~\eqref{memory-gpu}--\eqref{cpu}, it can be deactivated. The resulting solution is feasible and its objective is lower by $P^{\mathrm{idle}}$, which contradicts optimality.

\bibliographystyle{IEEEtran}
\bibliography{bibliography}


\begin{IEEEbiography}[{\includegraphics[width=1in,height=1.25in,clip,keepaspectratio]{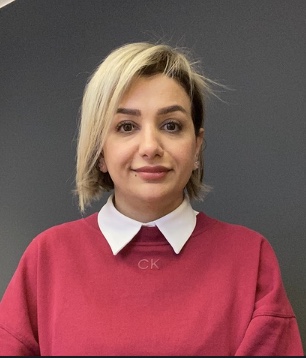}}]{Niloofar Mohamadi}
is Principal Software Engineer at zTouch Networks. She received her Ph.D. in Electrical and Computer Engineering from Ontario Tech University, Canada, in 2023. Her research interests include AI-RAN, GPU resource sharing and workload placement in cloud-native 5G/6G networks, and combinatorial optimization for network orchestration.
\end{IEEEbiography}

\begin{IEEEbiography}[{\includegraphics[width=1in,height=1.25in,clip,keepaspectratio]{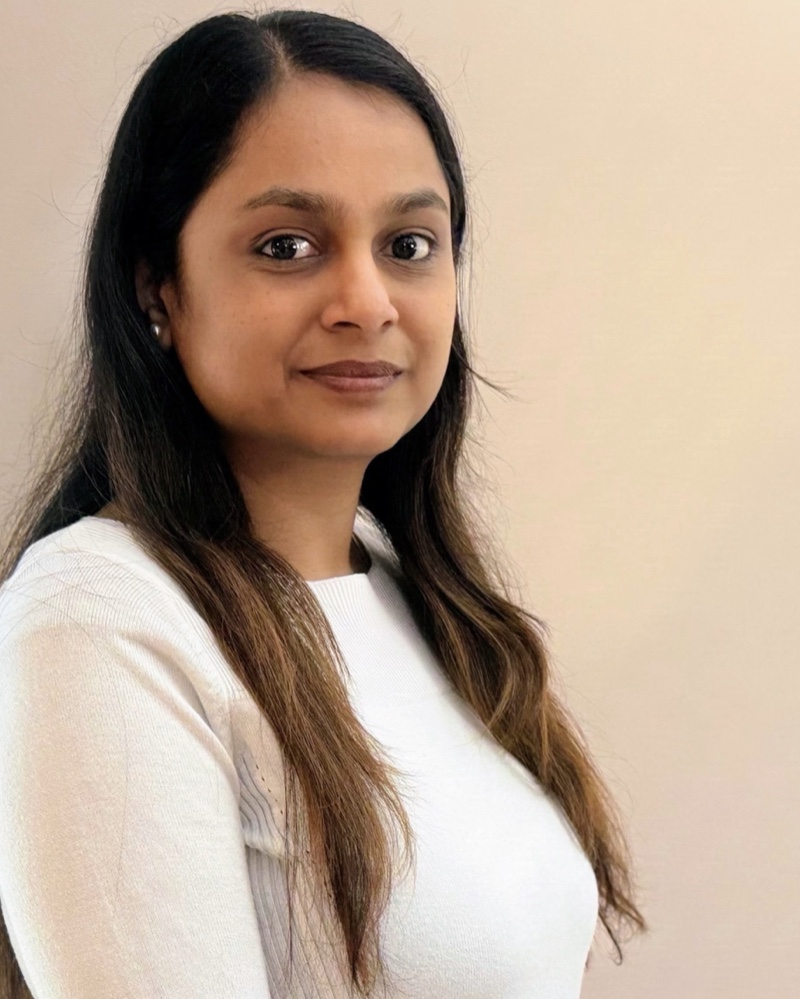}}]{Reshma Prasad} is a Research Scientist at the Institute for Intelligent Networked Systems, Northeastern University, Boston. She received her Ph.D. degree in Computer Science and Engineering from the Indian Institute of Technology Palakkad, India, in 2024. Her research interests include AI-native wireless networks, resource optimization, and intelligent network control for next-generation wireless systems. Her work bridges theory, system design, and experimental validation to develop efficient and trustworthy communication networks.
\end{IEEEbiography}

\begin{IEEEbiography}[{\includegraphics[width=1in,height=1.25in,clip,keepaspectratio]{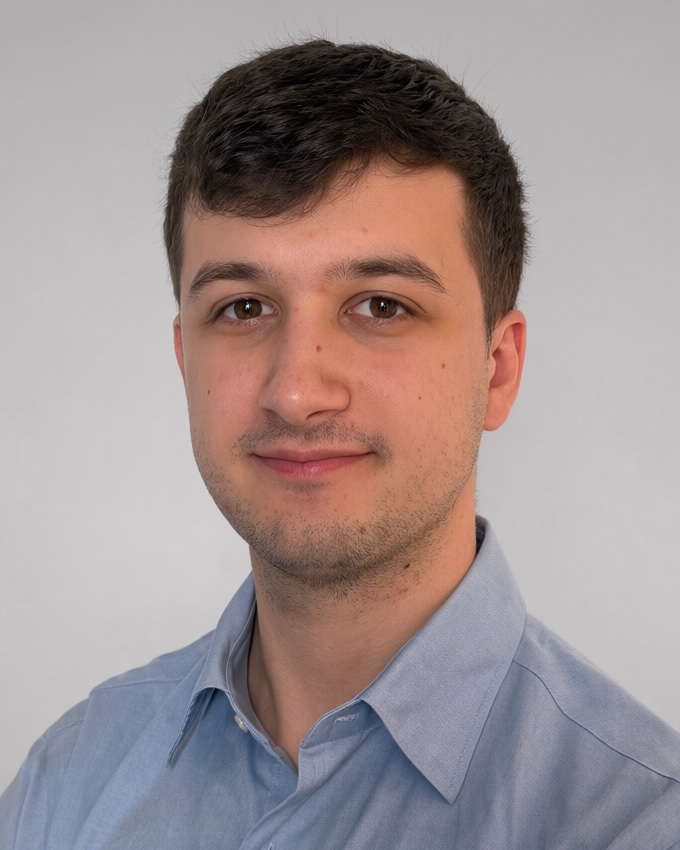}}]{Alessandro Vacca} is a Software Engineer at Realynx in Milan, Italy. He received the M.Sc. degree in Computer Science and Engineering from Politecnico di Milano, Italy, in 2026. He was a Visiting Student at the Institute for Intelligent Networked Systems, Northeastern University, Boston, where he worked on GPU sharing and Kubernetes scheduling for AI-RAN. He received the Innovation Award at the NSF SpectrumX Data \& Algorithm Competition. His research interests include GPU resource management, cloud-native orchestration, and systems support for machine learning.
\end{IEEEbiography}

\begin{IEEEbiography}[{\includegraphics[width=1in,height=1.25in,clip,keepaspectratio]{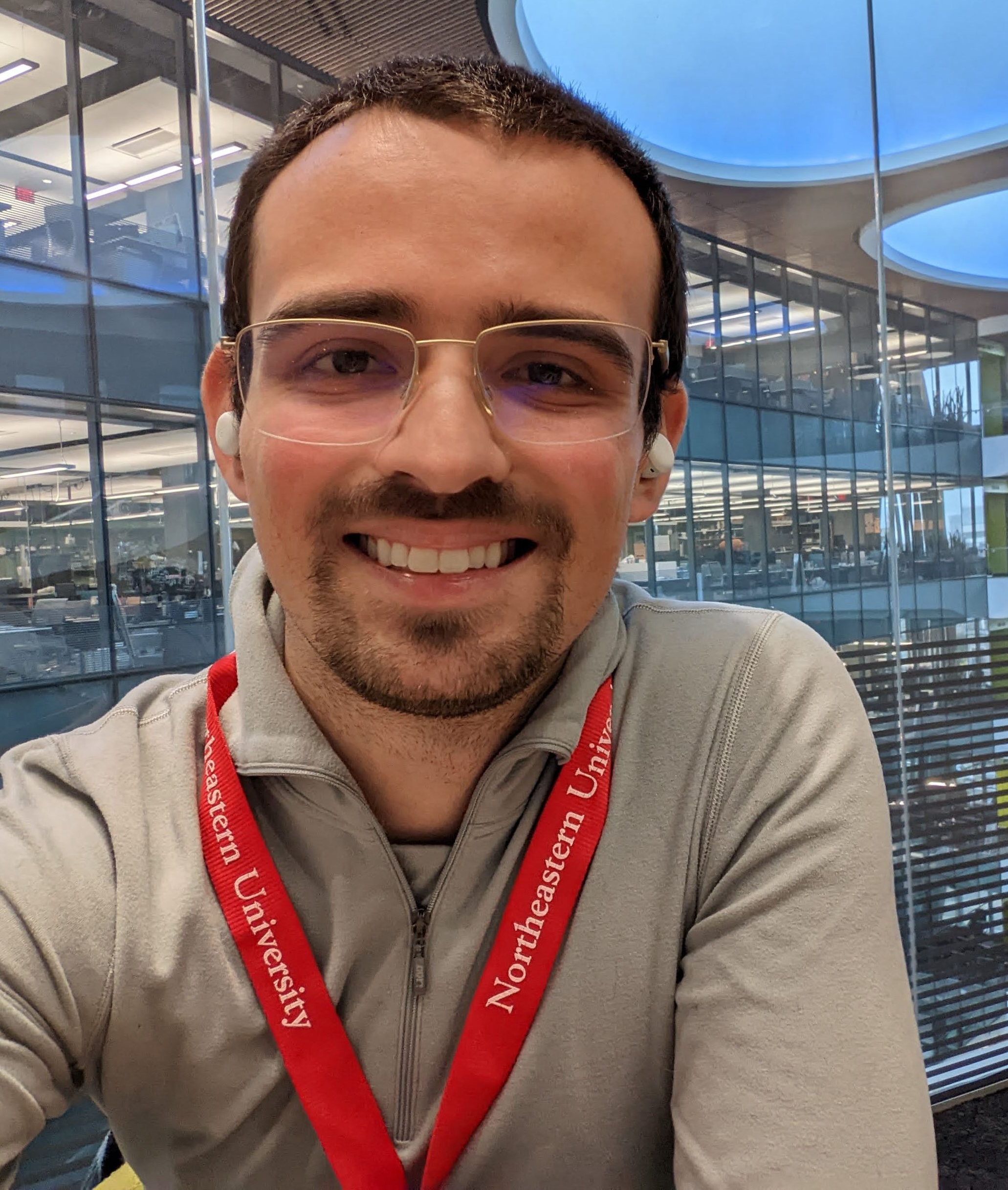}}]{Stefano Maxenti} is a Ph.D. Candidate in Computer Engineering at the Institute for the Wireless Internet of Things (WIoT) at Northeastern University, under Prof. Tommaso Melodia. He received a B.Sc. in Engineering of Computing Systems in 2020 and a M.Sc. in Telecommunication Engineering in 2023 from Politecnico di Milano, Italy. His research is linked with AI applications for wireless communications and orchestration, integration, and automation of O-RAN networks.
\end{IEEEbiography}

\begin{IEEEbiography}[{\includegraphics[width=1in,height=1.25in,clip,keepaspectratio]{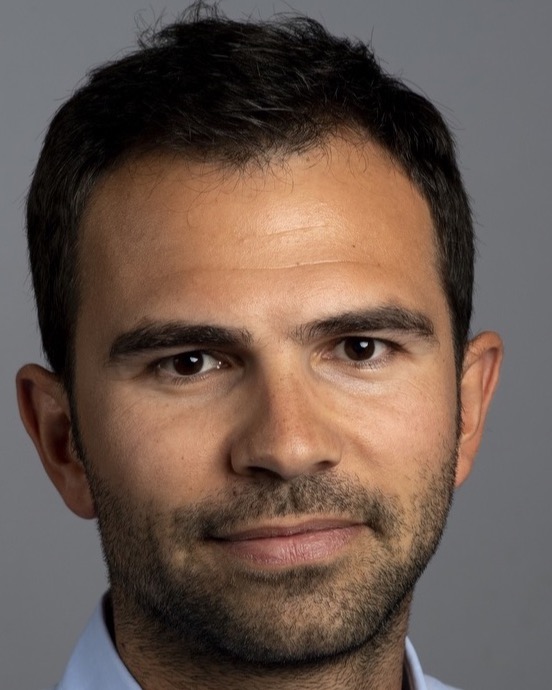}}]{Salvatore D’Oro} is the CTO and co-founder of zTouch Networks, a company focused on the development of zero-touch automation solutions for O-RAN systems. He is also a Research Associate Professor at Northeastern University. He received his Ph.D. degree from the University of Catania and is an Area Editor of the Elsevier journal \emph{Computer Communications}. He serves on the TPC of IEEE INFOCOM, IEEE CCNC, IEEE ICC, and IFIP Networking. He is one of the contributors to OpenRAN Gym, the first open-source research platform for AI/ML applications in the Open RAN. His research interests include optimization, AI, and network slicing for NextG Open RANs.
\end{IEEEbiography}

\begin{IEEEbiography}[{\includegraphics[width=1in,height=1.25in,keepaspectratio]{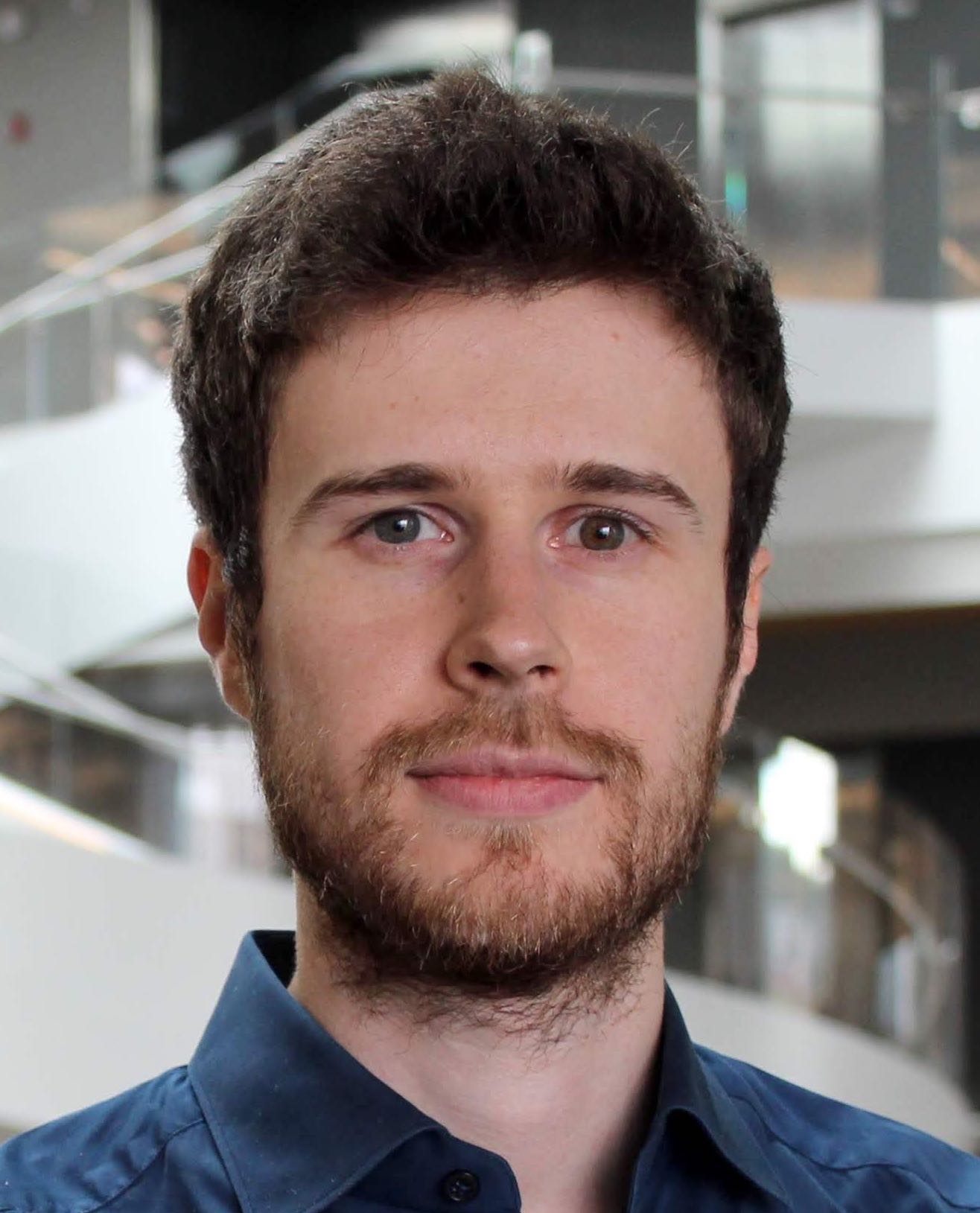}}]{Leonardo Bonati} is the Head of Engineering at zTouch Networks SRL, Milan, Italy. He received a Ph.D. degree in Computer Engineering from Northeastern University in 2022 and was an Associate Research Scientist at Northeastern until 2026. His main research focuses on softwarized approaches for the Open Radio Access Network (RAN) of the next generation of cellular networks, on O-RAN-managed networks, and on network automation, orchestration, and virtualization. He was awarded the 2024 Mario Gerla Award for Research in Computer Science. Leonardo served as TPC co-chair for the IEEE DTwin 2025 workshop, as co-chair for the track on Testbeds, Experimentation and Datasets for Communications and Networking of IEEE CCNC 2025, and as guest editor of the special issue of Elsevier Computer Networks on Advances in Experimental Wireless Platforms and Systems.
\end{IEEEbiography}

\begin{IEEEbiography}[{\includegraphics[width=1in,height=1.25in,keepaspectratio]{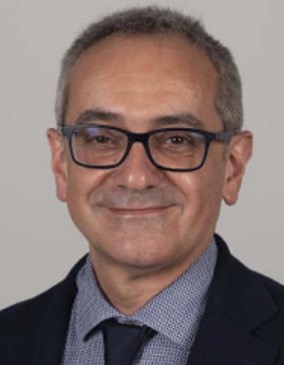}}]{Antonio Capone}
is a Professor at Politecnico di Milano (Technical University
of Milan). His main research activities include radio
resource management in wireless networks, traffic
management in software defined networks, network
planning, and optimization. He is author of more
than 250 publications on these topics. He contributes
to major international conferences on networking as
a technical program committee member. He is an
editor of IEEE Transactions on Mobile Computing,
Computer Networks, and Computer Communications, and served as an editor
for the ACM/IEEE Transactions on Networking from 2010 to 2014.
\end{IEEEbiography}

\begin{IEEEbiography}[{\includegraphics[width=1in,height=1.25in,clip,keepaspectratio]{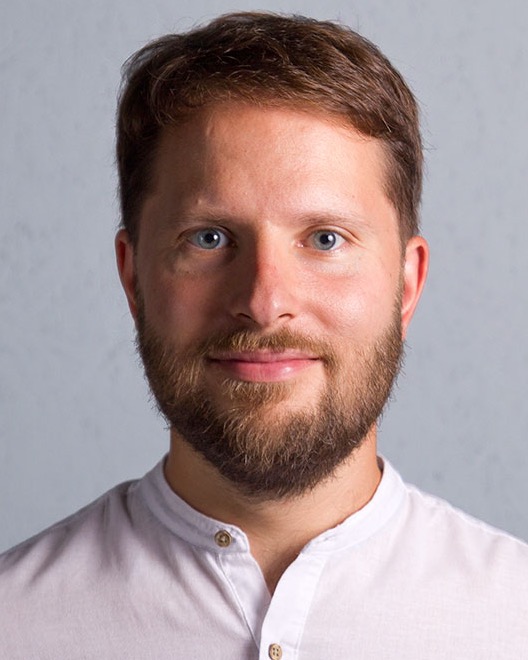}}]{Michele Polese} has been a Research Assistant Professor at the Institute for Intelligent Networked Systems, Northeastern University, Boston, since October 2023, and Technical Director for the Institute since July 2026. He received his Ph.D. from the Department of Information Engineering of the University of Padova in 2020. He then joined Northeastern University as a research scientist and part-time lecturer in 2020.
\end{IEEEbiography}

\begin{IEEEbiography}[{\includegraphics[width=1in,height=1.25in,clip,keepaspectratio]{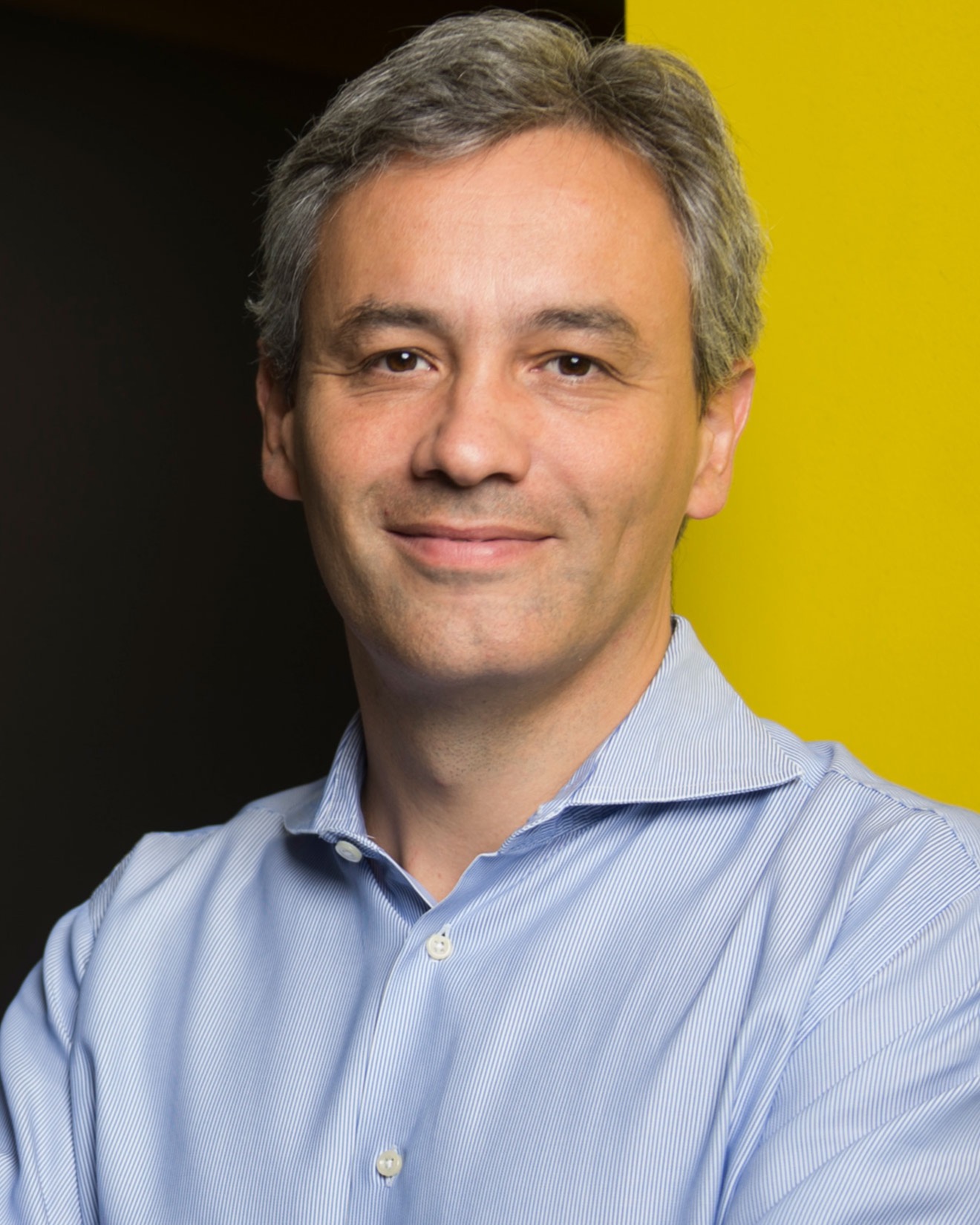}}]{Tommaso Melodia}
is the William Lincoln Smith Chair Professor with the Department of Electrical and Computer Engineering at Northeastern University in Boston. He is also the Founding Director of the Institute for Intelligent Networked Systems. He received his Ph.D. in Electrical and Computer Engineering from the Georgia Institute of Technology in 2007. He is a recipient of the National Science Foundation CAREER award. Prof. Melodia has served as Associate Editor of IEEE Transactions on Wireless Communications, IEEE Transactions on Mobile Computing, Elsevier Computer Networks, among others.
He has served as Technical Program Committee Chair for IEEE INFOCOM 2018, General Chair for IEEE SECON 2019, ACM Nanocom 2019, and ACM WUWnet 2014.
Prof. Melodia is the Director of Research for the Platforms for Advanced Wireless Research (PAWR) Project Office, a \$100M public-private partnership to establish four city-scale platforms for wireless research to advance the US wireless ecosystem in years to come. Prof. Melodia’s research on modeling, optimization, and experimental evaluation of Internet-of-Things and wireless networked systems has been funded by the National Science Foundation, the Air Force Research Laboratory, the Office of Naval Research, DARPA, and the Army Research Laboratory. Prof. Melodia is a Distinguished Member of the ACM.
\end{IEEEbiography}

\end{document}